\documentclass[preprint,12pt,authoryear]{elsarticle}

\usepackage[margin=1in]{geometry}
\usepackage[T1]{fontenc}
\usepackage[utf8]{inputenc}
\usepackage{amsmath,amssymb,amsfonts,mathtools,amsthm,bm}
\usepackage{graphicx}
\usepackage{subcaption}
\usepackage{booktabs}
\usepackage{xcolor}
\usepackage{hyperref}
\hypersetup{colorlinks=true, linkcolor=blue!50!black, citecolor=blue!50!black, urlcolor=blue!50!black}

\newcommand{\OM}{\mathrm{OM}}

\DeclareMathOperator{\supp}{supp}

\usepackage[table]{xcolor}
\definecolor{ICOneCell}{HTML}{DDEBF7}
\definecolor{ICTwoCell}{HTML}{E2F0D9}
\definecolor{ICFailureCell}{HTML}{FCE4D6}

\usepackage{tikz}
\usetikzlibrary{positioning, fit, calc, arrows.meta, backgrounds, shapes.geometric}
\usepackage{enumitem}

\usepackage{amsthm}
\usepackage{float}
\usepackage{import}
\usepackage{orcidlink}

\providecommand{\comment}[1]{}
\providecommand{\mycomment}[1]{}

\providecommand{\attack}{\textsc{Attack}}
\providecommand{\retreat}{\textsc{Retreat}}

\theoremstyle{plain}
\newtheorem{theorem}{Theorem}[section]
\newtheorem{lemma}[theorem]{Lemma}
\newtheorem{proposition}[theorem]{Proposition}
\newtheorem{corollary}[theorem]{Corollary}

\theoremstyle{definition}
\newtheorem{definition}[theorem]{Definition}
\newtheorem{subdefinition}{Corollary Definition}[theorem]

\newtheorem{assumption}[theorem]{Assumption}
\newtheorem{example}[theorem]{Example}

\theoremstyle{remark}
\newtheorem{remark}[theorem]{Remark}

\newcommand{\includepdftexorplaceholder}[2]{%
  \IfFileExists{figures/#1.pdf_tex}{%
    \begingroup\def\svgwidth{#2}\import{figures/}{#1.pdf_tex}\endgroup%
  }{%
    \IfFileExists{figures/#1.pdf}{%
      \includegraphics[width=#2]{figures/#1.pdf}%
    }{%
      \fbox{%
        \begin{minipage}[c][0.18\textheight][c]{0.78\linewidth}
        \centering Missing figure: \texttt{#1}\\
        Add \texttt{figures/#1.pdf\_tex} or \texttt{figures/#1.pdf}.
        \end{minipage}%
      }%
    }%
  }%
}

\usepackage{soul}
\usepackage[most]{tcolorbox}

\colorlet{lbcolor}{blue}
\colorlet{corrcolor}{red}
\newcommand{\corropacity}{0.12} %
\colorlet{corrinlinecolor}{corrcolor!12} %

\newcommand{\lb}[1]{%
  \begingroup
  \color{lbcolor}%
  #1%
  \endgroup}

\usepackage{soul}
\setstcolor{red}

\makeatletter
\newtcolorbox{corrbox}{%
  enhanced, breakable, parbox=false,
  frame hidden, boxrule=0pt, arc=0pt, boxsep=0pt,
  colback=corrcolor, opacityback=\corropacity,
  left=3pt, right=3pt, top=2pt, bottom=2pt,
  grow to left by=3pt, grow to right by=3pt,
  colupper=corr@text, before upper=\corr@startpar,
  before skip=\medskipamount, after skip=\medskipamount}
\sethlcolor{corrinlinecolor}
\AtBeginDocument{%
  \soulregister{\cite}{7}\soulregister{\citep}{7}\soulregister{\citet}{7}%
  \soulregister{\ref}{7}\soulregister{\eqref}{7}\soulregister{\label}{7}%
  \soulregister{\autoref}{7}\soulregister{\lb}{7}}

\newcommand{\corrinline}[1]{\hl{#1}}
\newif\ifcorr@block
\newif\ifcorr@inline
\newif\ifcorr@midpar
\newif\ifcorr@space
\newlength{\corr@parindent}
\colorlet{corr@text}{black}
\newcommand{\corrblock}[1]{%
  \ifhmode\corr@midpartrue\else\corr@midparfalse\fi
  \colorlet{corr@text}{.}%
  \setlength{\corr@parindent}{\parindent}%
  \begin{corrbox}#1\end{corrbox}%
  \ifcorr@midpar\par\noindent\expandafter\ignorespaces\fi}
\def\corr@startpar{%
  \ifcorr@midpar\else\expandafter\corr@startpar@\fi}
\def\corr@startpar@{\@ifnextchar\relax\corr@startpar@@\corr@startpar@@}
\def\corr@startpar@@{%
  \ifx\@let@token\ignorespaces
    \let\corr@nxt\corr@skipign
  \else
    \let\corr@nxt\relax
    \ifcat\noexpand\@let@token a\corr@indent\else
    \ifcat\noexpand\@let@token .\corr@indent\else
    \ifcat\noexpand\@let@token $\corr@indent\fi\fi\fi
  \fi
  \corr@nxt}
\def\corr@skipign\ignorespaces{\corr@startpar@}
\def\corr@indent{\noindent\hskip\corr@parindent\relax}
\long\def\corr@find#1#2{%
  \long\def\corr@f@nd##1#1##2\corr@end{\def\corr@rest{##2}}%
  \corr@f@nd#2#1\corr@end
  \ifx\corr@rest\@empty\else\corr@blocktrue\fi}
\long\def\corr@scan#1{%
  \corr@blockfalse
  \corr@find\par{#1}\corr@find\begin{#1}\corr@find\[{#1}%
  \corr@find\section{#1}\corr@find\subsection{#1}%
  \corr@find\subsubsection{#1}\corr@find\paragraph{#1}%
  \corr@find\item{#1}\corr@find\\{#1}\corr@find\noindent{#1}%
  \corr@find\centering{#1}}
\newcommand{\corr}[1]{%
  \corr@scan{#1}%
  \ifcorr@block
    \expandafter\@firstoftwo
  \else
    \expandafter\@secondoftwo
  \fi
  {\corrblock{#1}}%
  {\ifvmode
     \expandafter\@firstoftwo
   \else
     \expandafter\@secondoftwo
   \fi
   {\long\def\corr@arg{#1}\corr@peek}%
   {\corrinline{#1}}}}
\def\corr@peek{\futurelet\corr@tok\corr@peek@}
\def\corr@peek@{%
  \ifx\corr@tok\@sptoken\corr@spacetrue\else\corr@spacefalse\fi
  \@ifnextchar\relax\corr@decide\corr@decide}
\def\corr@decide{%
  \corr@inlinefalse
  \ifcat\noexpand\@let@token a\corr@inlinetrue\fi
  \ifcat\noexpand\@let@token .\corr@inlinetrue\fi
  \ifcat\noexpand\@let@token $\corr@inlinetrue\fi
  \ifx\@let@token\bgroup\corr@inlinetrue\fi
  \ifcorr@inline
    \def\corr@next{\expandafter\corrinline\expandafter{\corr@arg}%
      \ifcorr@space\space\fi}%
  \else
    \def\corr@next{\expandafter\corrblock\expandafter{\corr@arg}}%
  \fi
  \corr@next}
\makeatother
\makeatletter\@ifundefined{ExplSyntaxOn}{\usepackage{expl3}}{}\makeatother
\ExplSyntaxOn
\tl_new:N \l__corr_arg_tl
\tl_new:N \l__corr_dollar_tl
\tl_set:Nn \l__corr_dollar_tl { $ }
\cs_new_protected:Npn \__corr_hl:n #1 {
  \tl_set:Nn \l__corr_arg_tl {#1}
  \regex_replace_all:nnN { \c{\(} | \c{\)} } { \u{l__corr_dollar_tl} }
    \l__corr_arg_tl
  \exp_args:NV \hl \l__corr_arg_tl
}
\cs_new_eq:NN \corrhl \__corr_hl:n
\ExplSyntaxOff
\renewcommand{\corrinline}[1]{\corrhl{#1}}

\newcommand{\figureSolveGame}{%
\begin{figure}[H]
\centering
\begin{subfigure}[t]{0.48\linewidth}
\centering
\begin{tikzpicture}[
    every node/.style={font=\scriptsize},
    box/.style={rectangle, draw, rounded corners=3pt, fill=blue!7,
                minimum height=25pt, minimum width=146pt, align=center},
    arr/.style={-{Latex[length=4pt]}, thick},
    steplbl/.style={fill=white, inner sep=2pt, align=center,
                   font=\scriptsize}
]
\path[use as bounding box] (-2.75,-1.58) rectangle (2.75,4.85);
\node[anchor=north,inner sep=0pt,font=\scriptsize\bfseries] at (0,4.85)
  {Belief at round $r-1$};
\node[box] (prior) at (0,3.90)
  {$\pi_i^{(r-1)}(\cdot\mid I_i^{(r-1)})
    \in\Delta\bigl(I_i^{(r-1)}\bigr)$};
\node[box] (pred) at (0,1.95)
  {$\widehat{\pi}_i^{(r)}(\cdot\mid I_i^{(r-1)})
    \in\Delta\bigl(\mathcal{X}^{(r)}\bigr)$};
\node[box] (post) at (0,0)
  {$\pi_i^{(r)}(\cdot\mid I_i^{(r)})
    \in\Delta\bigl(I_i^{(r)}\bigr)$};
\draw[arr] (prior) -- node[steplbl]
  {predict round $r$\\Eq.~\eqref{eq:belief-prediction}} (pred);
\draw[arr] (pred) -- node[steplbl]
  {condition on $I_i^{(r)}$\\and update, Eq.~\eqref{eq:belief-update}} (post);
\node[font=\scriptsize,black!65,anchor=north,inner sep=0pt,align=center,
      text width=5.5cm] at (0,-0.63)
  {From an on-path predecessor:\\
   zero normalizer $\Rightarrow$ off-path successor.};
\end{tikzpicture}
\caption{Bayesian filtering for player $G_i$.}
\label{fig:gnm-filter}
\end{subfigure}\hfill
\begin{subfigure}[t]{0.48\linewidth}
\centering
\begin{tikzpicture}[
    every node/.style={font=\scriptsize},
    box/.style={rectangle, draw, rounded corners=3pt, fill=green!8,
                minimum height=25pt, minimum width=146pt, align=center},
    arr/.style={-{Latex[length=4pt]}, thick},
    steplbl/.style={fill=white, inner sep=2pt, align=center,
                   font=\scriptsize}
]
\path[use as bounding box] (-2.75,-1.58) rectangle (2.75,4.85);
\node[anchor=north,inner sep=0pt,font=\scriptsize\bfseries] at (0,4.85)
  {Terminal value at round $R$};
\node[box] (terminal) at (0,3.90)
  {$V_i^{(R)}(J;\mu)=\displaystyle\sum_{z\in J}\mu(z)u_i(z)$};
\node[box] (value) at (0,1.95)
  {$V_i^{(r)}(I;\mu)=\displaystyle\max_{a_i\in A_i^{(r)}(I)}
      Q_i^{(r)}(I,a_i;\mu)$};
\node[box] (action) at (0,0)
  {$a_i^\star\in\displaystyle\arg\max_{a_i\in A_i^{(r)}(I)}
      Q_i^{(r)}(I,a_i;\mu)$};
\draw[arr] (terminal) -- node[steplbl]
  {backward induction\\with induced posteriors} (value);
\draw[arr] (value) -- node[steplbl]
  {iterate $r\downarrow0$\\and select maximizing actions} (action);
\node[font=\scriptsize,black!65,anchor=north,inner sep=0pt,align=center,
      text width=6.7cm] at (0,-0.63)
  {Pure best response from the starting belief\\
   against fixed $\sigma_{-i}$ (Corollary~\ref{lem:pure-best-response}).};
\end{tikzpicture}
\caption{Optimal continuation for player $G_i$.}
\label{fig:gnm-bellman}
\end{subfigure}
\caption{Belief updating and best-response computation for player $G_i$.
In panel~(a), the player starts from an on-path information set $I_{i}^{(r-1)}$, predicts the distribution over round-$r$ nodes under $\sigma$, and conditions it on the new private view $I_{i}^{(r)}$, including the player's own realized action.
A zero normalizer identifies an off-path successor.
In panel~(b), backward induction with $\sigma_{-i}$ fixed computes continuation values from terminal expected utilities (Theorem~\ref{thm:bellman}). At each successor reached with positive
probability, Eq.~\eqref{eq:controlled-posterior} gives the posterior
induced by the current belief and the action being evaluated. Selecting
a maximizing action at each step gives a pure best response from the
specified starting information set $I$ and belief $\mu$.}
\label{fig:solve-game}
\end{figure}%
}

\newcommand{\figureAgreementEncoding}{
\begin{figure}[t]
\centering
\begin{tikzpicture}[
    >={Latex[length=2.6mm, width=2.1mm]},
    world/.style={draw=black!58, line width=0.55pt, rounded corners=5pt,
                  minimum width=5.25cm, minimum height=6.2cm},
    inner/.style={draw=black!72, line width=0.5pt, rounded corners=3pt, fill=blue!7,
                  minimum width=4.1cm, minimum height=1.9cm, align=center,
                  font=\small\bfseries},
    worldhead/.style={font=\bfseries, align=center},
    midlabel/.style={font=\small, align=center},
    caption/.style={font=\scriptsize\itshape, align=center, text width=4.3cm,
                    color=black!70},
    arrowstyle/.style={->, line width=0.85pt, draw=black!78},
    arrowlbl/.style={font=\footnotesize, align=center, inner sep=2pt},
    thmlbl/.style={font=\small\bfseries, fill=black!5, draw=black!60, line width=0.5pt,
                   rounded corners=3pt, align=center,
                   minimum width=2.5cm, minimum height=1.85cm},
]
\node[world] (lw) at (-4.35, 0) {};
\node[worldhead, anchor=north] at ([yshift=-4mm]lw.north) {Distributed Computing};
\node[midlabel, anchor=north] at ([yshift=-11mm]lw.north)
     {Deterministic protocols~$\mathcal{P}$\\ for the game $G^{(n,m)}$};
\node[inner] (lhigh) at (-4.35, -0.15) {Agreement-achieving\\protocols};
\node[caption, anchor=north] at ([yshift=-3mm]lhigh.south)
     {combinatorial property: $\mathbf{IC1}\wedge\mathbf{IC2}$ at every on-path
      reachable terminal node};

\node[world] (rw) at (4.35, 0) {};
\node[worldhead, anchor=north] at ([yshift=-4mm]rw.north) {Game Theory};
\node[midlabel, anchor=north] at ([yshift=-11mm]rw.north)
     {Protocol-encoded\\ assessments $(\sigma^{\mathcal{P}},\pi^{\mathcal{P}})$};
\node[inner, fill=green!8] (rhigh) at (4.35, -0.15) {Nash--Pareto\\equilibria};
\node[caption, anchor=north] at ([yshift=-3mm]rhigh.south)
     {equilibrium property: on-path sequential rationality $+$ Pareto
      efficiency of the loyal-conditioned welfare};

\coordinate (laUp) at ([yshift=7mm]lhigh.east);
\coordinate (laDn) at ([yshift=-7mm]lhigh.east);
\coordinate (raUp) at ([yshift=7mm]rhigh.west);
\coordinate (raDn) at ([yshift=-7mm]rhigh.west);
\draw[arrowstyle] (laUp) -- (raUp);
\draw[arrowstyle] (raDn) -- (laDn);

\node[thmlbl] at (0, -0.15)
     {Theorem~\ref{thm:main-equivalence}\\[1pt]\footnotesize{(characterization)}};

\node[arrowlbl, anchor=south] at (0, 0.87)
     {\textbf{encoding}\\(Def.~\ref{def:protocol-encoding})};
\node[arrowlbl, anchor=north] at (0,-1.17)
     {\textbf{protocol read-off}};
\end{tikzpicture}
\caption{Conceptual contribution of the paper. Theorem~\ref{thm:main-equivalence}
establishes a correspondence between deterministic protocols satisfying the
interactive consistency conditions $\mathbf{IC1}$ and $\mathbf{IC2}$
(Definition~\ref{def:BGP}) at every on-path terminal node and
Nash--Pareto (Definition \ref{def:nash-pareto}) equilibrium assessments $(\sigma,\pi)$ of the Byzantine game $G^{(n,m)}$. Here, $\sigma$ represents the players' strategy profile and $\pi$ is their belief system. The Nash-Pareto equilibrium refinement combines on-path sequential rationality with Pareto efficiency of the loyal-conditioned welfare (Definition \ref{def:pareto}). The
forward correspondence is given by the protocol-encoding construction (Definition~\ref{def:protocol-encoding}); conversely, a protocol is recovered
from $(\sigma,\pi)$ by reading off the loyal action prescribed by $\sigma$ at each on-path information set.}
\label{fig:contribution}
\end{figure}
}

\newif\ifOMSideLabels
\OMSideLabelsfalse
\tikzset{
  omgeneral/.style={circle,draw=black,fill=blue!5,minimum size=7.2mm,
    inner sep=0pt,font=\small},
  omfaulty/.style={omgeneral,draw=red!65!black,fill=red!10,line width=.7pt},
  omghost/.style={omgeneral,draw=black!28,fill=black!3,text=black!38},
  omarrow/.style={-{Latex[length=1.7mm]},line width=.55pt},
  ombad/.style={omarrow,draw=red!65!black,dashed},
  omold/.style={omarrow,draw=black!25},
  omvalue/.style={font=\small,fill=white,inner sep=1.4pt},
  omheading/.style={font=\small\bfseries,align=center,anchor=north},
  ombox/.style={rounded corners=2pt,align=center,font=\small,
    text width=5.8cm,minimum height=1.02cm,inner sep=4pt,line width=.55pt},
  omtranscript/.style={ombox,draw=blue!55!black,fill=blue!4},
  omfailure/.style={ombox,draw=red!65!black,fill=red!6},
  omsuccess/.style={ombox,draw=green!45!black,fill=green!6},
  omplain/.style={font=\small,align=center},
  omside/.style={font=\fontsize{8}{9}\selectfont,text=black!55,
    align=left,anchor=west,inner sep=0pt}
}

\newcommand{\OMPanelFrame}{%
  \path[use as bounding box] (-.1,-.15) rectangle (17.35,4.95);
  \node[omheading] at (2,4.9) {Round 1: orders};
  \node[omheading] at (7,4.9) {Round 2: relays};
  \node[omheading] at (12.7,4.9) {Decision round};
  \draw[black!20] (4.5,0)--(4.5,4.45);
  \draw[black!20] (9.5,0)--(9.5,4.45);
}
\newcommand{\OMDecisionBoxes}[3]{%
  \node[omtranscript] (transcript) at (12.7,3.35) {#1};
  \node[#2] (decision) at (12.7,1.2) {#3};
  \node[inner sep=0pt,outer sep=0pt,font=\Large] (implication)
    at ($(transcript.south)!0.5!(decision.north)$) {$\Downarrow$};
  \ifOMSideLabels
    \node[omside] at (15.85,3.35) {private\\transcripts};
    \node[omside] at (15.85,1.2) {decisions\\$d_i$};
  \fi
}

\newcommand{\OMThreePanels}{%
\begin{tikzpicture}[x=1cm,y=1cm]
\OMPanelFrame
\node[omgeneral] (a0) at (2,3.6) {$G_0$};
\node[omgeneral] (a1) at (.5,1.3) {$G_1$};
\node[omfaulty] (a2) at (3.5,1.3) {$G_2$};
\draw[omarrow] (a0)--node[omvalue,left] {$1$}(a1);
\draw[omarrow] (a0)--node[omvalue,right] {$1$}(a2);
\node[omplain,font=\scriptsize,anchor=base] at (2,0) {Loyal commander; faulty $G_2$};
\node[omghost] (b0) at (7,3.6) {$G_0$};
\node[omgeneral] (b1) at (5.5,1.3) {$G_1$};
\node[omfaulty] (b2) at (8.5,1.3) {$G_2$};
\draw[omold] (b0)--node[omvalue,left,text=black!35] {$1$}(b1);
\draw[omold] (b0)--node[omvalue,right,text=black!35] {$1$}(b2);
\draw[omarrow] (b1) to[bend left=17] node[omvalue,above] {$1$}(b2);
\draw[ombad] (b2) to[bend left=17] node[omvalue,below] {$0$}(b1);
\node[omplain,font=\scriptsize,anchor=base] at (7,0) {Both relays are sent simultaneously.};
\OMDecisionBoxes{Loyal $G_1$ receives\\[3pt]$(1,0)$}
  {omfailure}{$d_1=\mathrm{majority}(1,0)=0$\\[3pt]$d_1\neq1$: \textbf{IC2 fails}}
\node[omplain,font=\scriptsize,anchor=base] at (12.7,0) {$G_2$'s output is arbitrary.};
\end{tikzpicture}%
}

\newcommand{\OMFaultyCommanderPanels}{%
\begin{tikzpicture}[x=1cm,y=1cm]
\OMPanelFrame
\node[omfaulty] (a0) at (2,3.6) {$G_0$};
\node[omgeneral] (a1) at (.4,1) {$G_1$};
\node[omgeneral] (a2) at (2,1) {$G_2$};
\node[omgeneral] (a3) at (3.6,1) {$G_3$};
\draw[ombad] (a0)--node[omvalue,left] {$v_1$}(a1);
\draw[ombad] (a0)--node[omvalue,right] {$v_2$}(a2);
\draw[ombad] (a0)--node[omvalue,right] {$v_3$}(a3);
\node[omgeneral] (b1) at (7,3.55) {$G_1$};
\node[omgeneral] (b2) at (5.5,1) {$G_2$};
\node[omgeneral] (b3) at (8.5,1) {$G_3$};
\draw[omarrow] (b1) to[bend left=13] node[omvalue,pos=.42,right] {$v_1$}(b2);
\draw[omarrow] (b2) to[bend left=13] node[omvalue,pos=.42,left] {$v_2$}(b1);
\draw[omarrow] (b1) to[bend left=13] node[omvalue,pos=.42,right] {$v_1$}(b3);
\draw[omarrow] (b3) to[bend left=13] node[omvalue,pos=.42,left] {$v_3$}(b1);
\draw[omarrow] (b2) to[bend left=13] node[omvalue,above] {$v_2$}(b3);
\draw[omarrow] (b3) to[bend left=13] node[omvalue,below] {$v_3$}(b2);
\OMDecisionBoxes{Each loyal $G_i$ receives\\[3pt]$(v_1,v_2,v_3)$}
  {omsuccess}{$d_1=d_2=d_3=\mathrm{majority}(v_1,v_2,v_3)$\\[3pt]\textbf{IC1}; \textbf{IC2} vacuous}
\end{tikzpicture}%
}

\newcommand{\OMLoyalCommanderPanels}{%
\begin{tikzpicture}[x=1cm,y=1cm]
\OMPanelFrame
\node[omgeneral] (a0) at (2,3.6) {$G_0$};
\node[omgeneral] (a1) at (.4,1) {$G_1$};
\node[omgeneral] (a2) at (2,1) {$G_2$};
\node[omfaulty] (a3) at (3.6,1) {$G_3$};
\draw[omarrow] (a0)--node[omvalue,left] {$v$}(a1);
\draw[omarrow] (a0)--node[omvalue,right] {$v$}(a2);
\draw[omarrow] (a0)--node[omvalue,right] {$v$}(a3);
\node[omgeneral] (b1) at (7,3.55) {$G_1$};
\node[omgeneral] (b2) at (5.5,1) {$G_2$};
\node[omfaulty] (b3) at (8.5,1) {$G_3$};
\draw[omarrow] (b1) to[bend left=13] node[omvalue,pos=.42,right] {$v$}(b2);
\draw[omarrow] (b2) to[bend left=13] node[omvalue,pos=.42,left] {$v$}(b1);
\draw[omarrow] (b1) to[bend left=13] node[omvalue,pos=.42,right] {$v$}(b3);
\draw[ombad] (b3) to[bend left=13] node[omvalue,pos=.42,left] {$w_1$}(b1);
\draw[omarrow] (b2) to[bend left=13] node[omvalue,above] {$v$}(b3);
\draw[ombad] (b3) to[bend left=13] node[omvalue,below] {$w_2$}(b2);
\OMDecisionBoxes{$G_1$ receives $(v,v,w_1)$\\[3pt]$G_2$ receives $(v,v,w_2)$}
  {omsuccess}{$d_1=d_2=v$\\[3pt]\textbf{IC2}; hence \textbf{IC1}}
\end{tikzpicture}%
}

\usepackage{etoolbox}
\usepackage{hyperref}

\makeatletter
\patchcmd{\ps@pprintTitle}
  {Preprint submitted to}
  {Preprint to be submitted to}
  {}{}
\makeatother

\journal{Games and Economic Behavior}

\begin{document}

\begin{frontmatter}

\title{Discovering Efficient Byzantine Agreement Protocols through Nash–Pareto Equilibria}

\author[ethz]{Lorenzo Biagi\fnref{equal}\corref{cor1}}
\author[ethz]{Sabina Dr{\u a}goi\orcidlink{0009-0008-9483-8424}\corref{cor1}\fnref{equal}}

\cortext[cor1]{Corresponding authors:
\href{mailto:lbiagi@ethz.ch}{\texttt{lbiagi@ethz.ch}},
 \href{mailto:sdragoi@ethz.ch}{\texttt{sdragoi@ethz.ch}}}

\fntext[equal]{These authors contributed equally to this work.}

\address[ethz]{Institute for Theoretical Physics, ETH Z\"{u}rich, Wolfgang-Pauli-Str. 27, 8093 Z\"{u}rich, Switzerland}

\begin{abstract}

Many coordination problems in distributed communication or computation require agents to reach a reliable collective outcome even when some participants deviate from their prescribed behavior. The Byzantine Generals' Problem (BGP) is a canonical example. However, its standard oral-messages protocol requires extensive message exchange, raising the question of whether more efficient alternatives exist.
We propose transforming such coordination problems into finite-horizon Bayesian extensive-form games whose Nash--Pareto equilibria can be synthesized into protocols. This provides a systematic method for generating protocols, potentially including more efficient alternatives to standard constructions. We develop the framework for the BGP and show that the standard solution protocol indeed corresponds to a Nash--Pareto equilibrium of the proposed game. More generally, in this framework, whenever agreement is possible, we prove that a deterministic protocol satisfies agreement and validity if and only if its protocol-encoding assessment is Nash--Pareto, provided the prior and the faulty strategies have full support.
Finally, we show that our method can identify protocols requiring fewer messages than standard ones by analyzing the example of five agents and at most one faulty party in BGP.


\end{abstract}

\end{frontmatter}

\section{Introduction}
\label{sec:introduction}

The Byzantine Generals' Problem introduced by \citet{Lamport1982} is one of the earliest formal models of fault-tolerant distributed computation. In its canonical binary formulation, a collection of generals must agree on a common decision even when an unknown subset of them is faulty and may behave arbitrarily. The standard solution is the recursive oral-message protocol $\mathrm{OM}(m)$, which has a  sharp threshold of tolerating at most $m < n/3$ faulty generals among a total of $n$ in the unauthenticated setting~\citep{PeaseShostakLamport1980,Lamport1982}.
Subsequent work developed protocols with improved resilience guarantees, but under richer assumptions, such as authenticated communication~\citep{DolevStrong1983}. Other work extended agreement to general communication graphs~\citep{Dolev1982} and to asynchronous systems~\citep{Bracha1987}.
Nevertheless, the BGP remains the canonical abstraction of distributed agreement in the presence of arbitrary faults and is the basis of modern applications such as replicated state machines and blockchain consensus~\citep{CastroLiskov1999,YinEtAl2019}.

\figureAgreementEncoding

Since the classical resilience threshold for the Byzantine Generals' Problem cannot be improved without changing the assumptions of the oral-message model~\citep{PeaseShostakLamport1980,Lamport1982}, we instead seek to improve upon the existing protocol $\mathrm{OM}(m)$ by reducing its communication cost.
Protocols that exchange fewer messages reduce communication overhead and can lower decision latency, which is particularly important in real-time distributed control systems such as fault-tolerant aircraft control~\citep{WensleyEtAl1978}.
Although the correctness of a given recursive protocol can often be verified efficiently, designing such a protocol is considerably harder due to the doubly exponentially large space of possible protocols: at any round, a general may send one binary message to each of the other $n-1$ participants and therefore has $2^{n-1}$ possible outgoing message vectors, which adds up to $2^{n(n-1)}$ joint message profiles across all participants.
Symmetry among loyal generals can reduce this search space, but it does not remove the need to evaluate the remaining exponentially many faulty deviations.

We therefore propose a systematic method for generating recursive communication protocols by formulating the problem as a Bayesian extensive-form game and searching for its Nash--Pareto equilibria.
Other existing game-theoretic approaches to protocol design typically start from a given protocol and study possible deviations from it under different behavioral assumptions. For example, the Byzantine--Altruistic--Rational model assumes that only some participants are strategic, while altruistic participants simply follow the prescribed protocol regardless of cost and Byzantine participants may behave arbitrarily~\citep{ClementEtAl2008,GorelkinaLarakiReynouard2025}, which is often the case in blockchain verification; see~\ref{app:refinement-comparison} for a brief comparison with BAR and other related models.

Crucially, our framework does not start from a fixed protocol. Instead, it searches the space of candidate protocols by identifying those whose encodings are Nash--Pareto equilibria.
This is possible because, for the BGP, we prove that the Nash--Pareto condition is equivalent to agreement for any deterministic protocol when the prior and the faulty strategies have full support (Corollary~\ref{cor:full-support}).
This correspondence allows us to search for valid protocols with lower communication costs and suggests a broader method for synthesizing efficient protocols for recursive coordination problems with a common objective and a bounded adversarial class.

After reviewing the BGP in Section~\ref{sec:bgp-preliminaries}, we formalize Byzantine agreement as the finite-horizon game $G^{(n,m)}$ in Section~\ref{sec:framework}. Then, in Sections~\ref{sec:on-path-pbne} and~\ref{sec:sequential-equilibrium}, we show that, when $n>3m$, every deterministic agreement-achieving protocol induces an on-path Perfect Bayesian Nash Equilibrium (PBNE) and that the natural recovery of $\mathrm{OM}(m)$ is a sequential equilibrium. Section~\ref{sec:agreement-encoding} establishes our main characterization: a deterministic protocol achieves agreement if and only if its encoding is Nash--Pareto. Finally, in Section~\ref{subsec:worked-example}, we use this result to recover $\mathrm{OM}(1)$ for $n=4,m=1$ and, more interestingly, identify a communication-minimal three-relay protocol for $n=5,m=1$ within a restricted search family.
More broadly, this framework offers a promising approach to automated protocol synthesis for coordination problems with bounded adversaries.

\section{The Byzantine Generals' Problem}
\label{sec:bgp-preliminaries}

This section reviews the Byzantine Generals' Problem in the oral-message model of \citet{Lamport1982} and introduces the notation used throughout the paper. Supporting proofs are deferred to~\ref{app:bgp-consensus-equivalence} and \ref{app:threshold}.

\subsection{Setup and the oral-message model}
\label{sec:bgp-setup}

\begin{definition}[Setup]
\label{def:bgp-setup}
There are $n$ generals. Their roles, the fault model, and the design objective are as follows.
\begin{itemize}
    \item \textbf{Roles.} One general is the \emph{commander}, who holds an initial value, taken for concreteness from the binary set $\{\attack{},\retreat{}\}$. The other $n-1$ generals are \emph{lieutenants}.
    \item \textbf{Fault model.} Up to $m$ generals, possibly including the commander, are \emph{traitors} and may deviate arbitrarily from the prescribed protocol. The remaining \emph{loyal} generals execute it exactly.
    \item \textbf{Objective.} Design a protocol after which every loyal lieutenant outputs a decision that satisfies the prescribed consistency and validity conditions.
\end{itemize}
\end{definition}

\begin{definition}[Oral-message model]
\label{def:oral-message}
In the \emph{oral-message model}, communication satisfies three assumptions, whose aim is to rule out message corruption and sender forgery, so the only remaining source of unreliability is the behavior of traitors, who may send arbitrary, inconsistent, or no messages.
\begin{description}[labelindent=1.5em, leftmargin=*, itemsep=2pt]
    \item[A1.] Every message sent by a loyal general is delivered correctly.
    \item[A2.] The recipient of a message identifies its sender.
    \item[A3.] The absence of a message can be detected.
\end{description}
\end{definition}

\begin{definition}[Byzantine Generals' Problem]
\label{def:BGP}
A protocol \emph{solves the Byzantine Generals' Problem} with $n$ generals and at most $m$ traitors if, on every execution, the following \emph{interactive consistency} conditions hold:
\begin{description}[labelindent=1.5em, leftmargin=*, itemsep=2pt]
    \item[IC1.] All loyal lieutenants obey the same order.
    \item[IC2.] If the commander is loyal, then every loyal lieutenant obeys the order sent by the commander.
\end{description}
\end{definition}

A related formulation, \emph{Byzantine consensus}, drops the distinguished commander and makes instead every general starts with its own input.
Whenever their inputs are all equal to some value, the goal is for all loyal generals to decide on the same output, equal to the shared value.
This symmetric variant fits settings with no privileged agent, such as distributed databases, blockchain validation, or sensor-network aggregation. The two formulations are interchangeable, see~\ref{app:bgp-consensus-equivalence}.

\subsection{The standard oral-message protocol and its fault-tolerance threshold}
\label{sec:bgp-threshold}

The standard solution to the BGP with $n$ generals and at most $0\leq m < n/3$ traitors in the oral-message model is the recursive protocol $\mathrm{OM}(m)$ of \citet{Lamport1982}. We first describe the protocol and illustrate its behavior in the smallest relevant cases, before establishing its fault-tolerance threshold (Theorems \ref{thm:impossibility}--\ref{thm:OM-correct}) that will guide our subsequent analysis.

Let $G_0$ be the commander and let $G_1,\ldots,G_{n-1}$ be the lieutenants. Suppose the commander holds an order
\[
    v\in\{\attack{},\retreat{}\}.
\]
\begin{definition}[$\OM$ protocol]
\label{def:OM}
The protocol $\mathrm{OM}(m)$ is defined recursively through:

\smallskip
\noindent\textit{Base case $\mathrm{OM}(0)$.}
The commander sends its order $v$ to every lieutenant. Each lieutenant outputs the value received, or \retreat{} if no message arrives.

\smallskip
\noindent\textit{Recursive case $\mathrm{OM}(m)$, $m>0$.}
\begin{enumerate}[
    label=\textup{$\mathrm{OM}(m).\arabic*$},
    ref=\textup{$\mathrm{OM}(m).\arabic*$},
    leftmargin=2.6em,
    align=left,
    itemsep=1pt,
    topsep=2pt,
    parsep=0pt
]
    \item The commander $G_0$ sends $v$ to every lieutenant $G_i$.

    \item Each $G_j$ records the value $v_j$ received from $G_0$, using \retreat{} if no message arrives. General $G_j$ then acts as commander for $\mathrm{OM}(m-1)$ with order $v_j$ and the other $n-2$ lieutenants. These recursive calls run in parallel, with messages distinguished by their forwarding paths.

    \item Each $G_i$ forms $(v_1,\ldots,v_{n-1})$, taking $v_i$ from the direct message in the preceding step and, for $j\neq i$, taking $v_j$ to be the value obtained from the copy of $\mathrm{OM}(m-1)$ led by $G_j$. It then decides
    \[
        d_i=\mathrm{majority}(v_1,\ldots,v_{n-1}).
    \]
    or \retreat{} if this value is not determined.
\end{enumerate}
The protocol $\mathrm{OM}(m)$ thus has $m+1$ rounds. During each round, all lieutenants send their messages simultaneously.
\end{definition}

\begin{figure}[H]
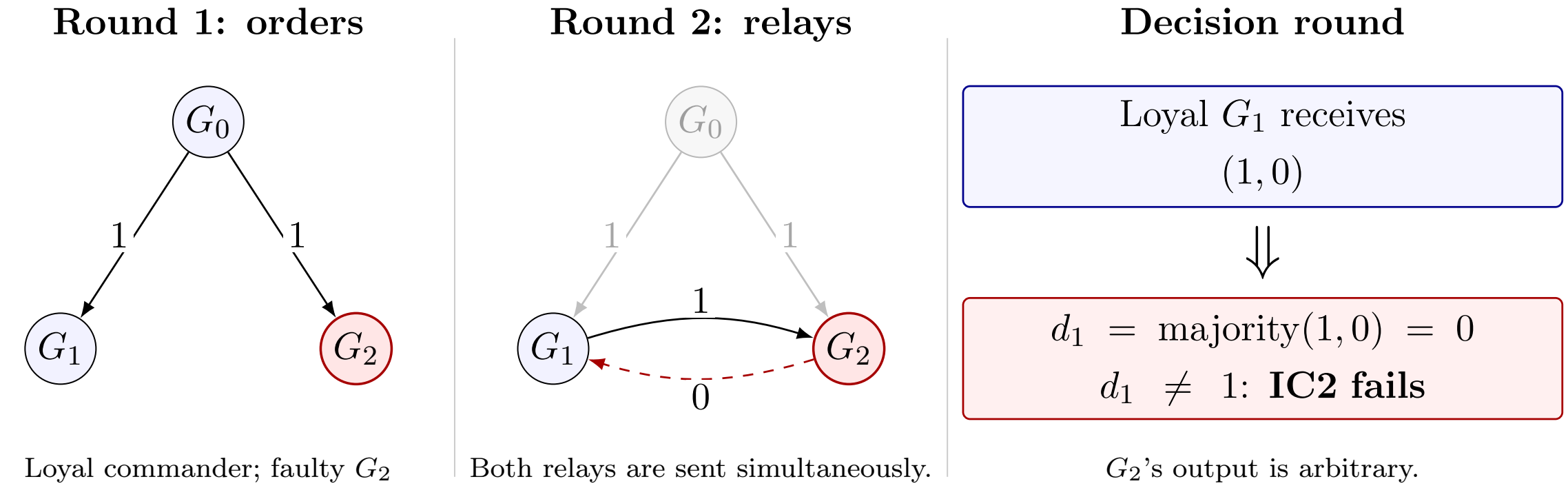

\centering
\resizebox{\linewidth}{!}{\OMThreePanels}
\caption{Example execution of $\mathrm{OM}(1)$ with $n=3$, a loyal
commander $G_0$, and one faulty lieutenant $G_2$. Circles denote generals
$G_i$; red circles and dashed red arrows mark faulty generals and their
messages. Here $1=\attack{}$ and $0=\retreat{}$. In the relay panel,
the commander and its earlier orders are shown in grey, while the decision panel shows the loyal lieutenant's private transcript and resulting decision $d_1$. The  \retreat{} report from $G_2$ leads $G_1$ to decide $d_1=0$ under the tie-breaking rule, violating \textbf{IC2}. With only one loyal lieutenant, \textbf{IC1} holds vacuously.}
\label{tab:om1-three-generals}
\end{figure}

\example[Non-agreement-reaching example]
Consider $n=3$, $m=1$, and a loyal commander with order $v=\attack{}$. Let $G_2$ be faulty. Figure~\ref{tab:om1-three-generals} shows the resulting $\OM(1)$ execution.

Theorem~\ref{thm:impossibility} below shows that this is not merely a failure of $\mathrm{OM}(1)$: no protocol can tolerate one faulty general when $n=3$.

\begin{figure}[ht]
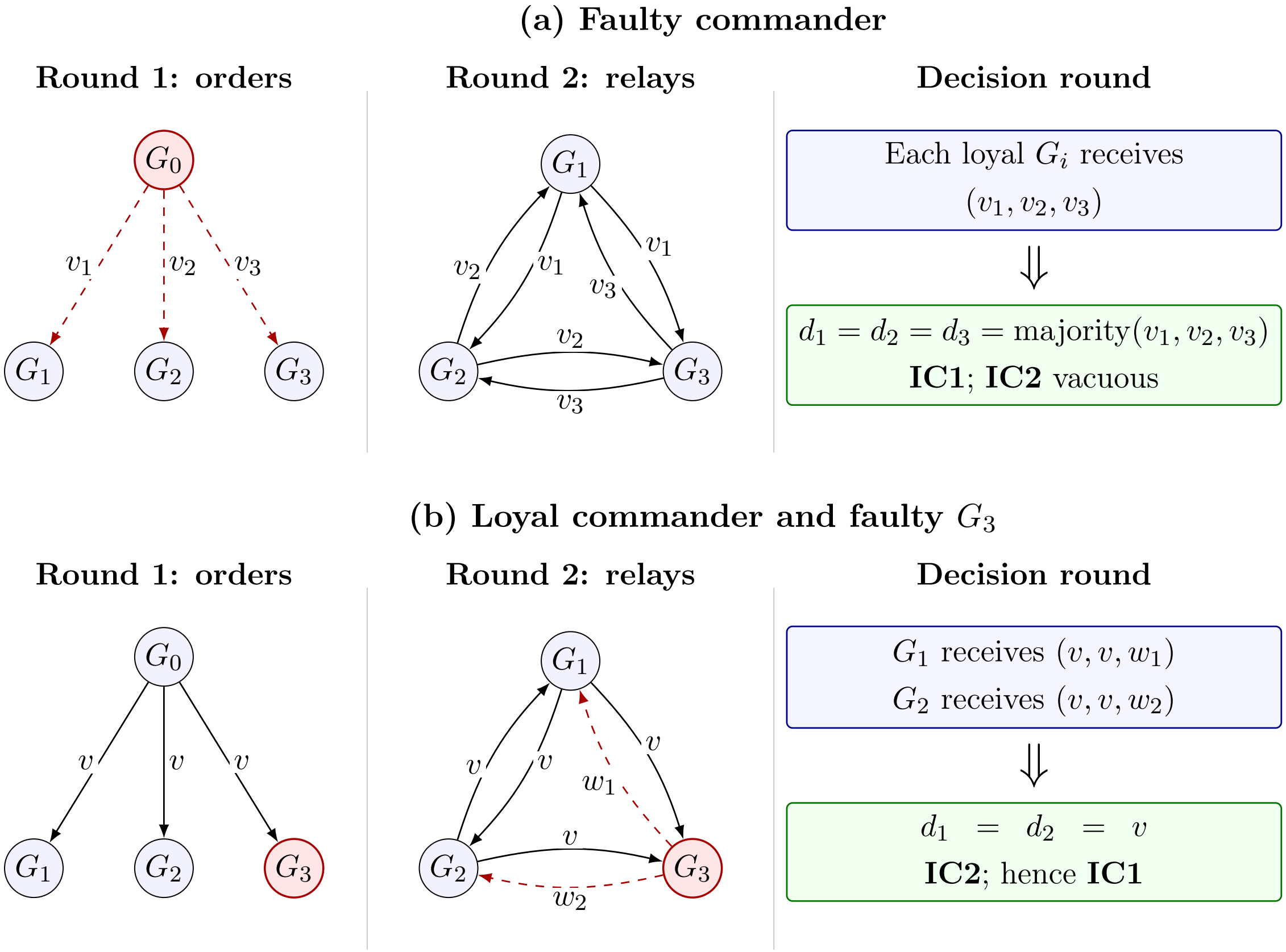

\centering
{\small\bfseries (a) Faulty commander}\par\smallskip
\resizebox{\linewidth}{!}{\OMFaultyCommanderPanels}
\par\medskip
{\small\bfseries (b) Loyal commander and faulty $G_3$}\par\smallskip
\resizebox{\linewidth}{!}{\OMLoyalCommanderPanels}
\caption{The two correctness cases for $\mathrm{OM}(1)$ execution with $n=4$ and $m=1$. Circles denote generals $G_i$, with commander $G_0$, and decisions are denoted by $d_i$.
Red circles and dashed red arrows mark faulty generals and their messages.
In scenario (a), every loyal lieutenant has received $(v_1,v_2,v_3)$ and decides to output its majority,  satisfying \textbf{IC1}; \textbf{IC2} imposes no condition because  the commander is faulty.
In scenario (b), each loyal lieutenant receives two copies of $v$, so $d_1=d_2=v$, satisfying \textbf{IC2}, and hence \textbf{IC1}.
The faulty reports $w_1,w_2$ are arbitrary and may differ, while $G_3$'s decision is unrestricted and does not affect agreement or validity.
By symmetry, the argument in (b) applies to any choice of faulty lieutenant.
Since the fault-free case is immediate, the two scenarios establish the correctness of $\mathrm{OM}(1)$ for $n=4$.}
\label{tab:om1-four-generals}
\end{figure}

\example[Agreement-reaching example]
Now consider $n=4$ and $m=1$. Figure~\ref{tab:om1-four-generals} illustrates the two single-fault scenarios required for correctness. When the commander is faulty, the relay round ensures a common view among the loyal lieutenants, whereas when a lieutenant is faulty, the majority rule preserves the commander's order.

\begin{theorem}[Impossibility bound]
\label{thm:impossibility}
The Byzantine Generals' Problem of Definition~\ref{def:BGP} %
admits a solution only if $n>3m$.
\end{theorem}

Following \citet{Lamport1982}, this obstruction can be understood intuitively with $n=3$ and $m=1$. Suppose a loyal $G_0$ sends \attack{} to both lieutenants, while a faulty $G_2$ instead reports \retreat{} to $G_1$. To satisfy \textbf{IC2}, $G_1$ must output \attack{}. Now suppose that $G_0$ is faulty and sends \attack{} to $G_1$ and \retreat{} to $G_2$, while both lieutenants are loyal and relay their received orders truthfully. The two scenarios are indistinguishable from the perspective of $G_1$, which must therefore output \attack{} in both. A symmetric argument forces $G_2$ to output \retreat{} in the second scenario, thereby violating \textbf{IC1}. The general bound is proved in ~\ref{app:impossibility}. Our game-theoretic embedding will provide a natural representation for this indistinguishability of private views, as illustrated in Figure~\ref{fig:game-tree}.

\begin{theorem}[Correctness of $\mathrm{OM}(m)$]
\label{thm:OM-correct}
For every $m\geq0$, if $n>3m$, the protocol $\mathrm{OM}(m)$ satisfies \textbf{IC1} and \textbf{IC2} in the presence of at most $m$ faulty generals.
\end{theorem}

Theorems~\ref{thm:impossibility} and~\ref{thm:OM-correct} are proved in~\ref{app:threshold}. Together, they establish that
the BGP is solvable if and only if $n>3m$. This threshold will serve as the classical reference point for the rest of the paper, where we will characterize agreement-achieving protocols through equilibrium conditions.

\section{The Byzantine Game}
\label{sec:framework}

The aim of this section is to provide a method for recasting problems such as the Byzantine Generals' Problem of Section~\ref{sec:bgp-preliminaries} as extensive-form Bayesian games with simultaneous moves and private communication. By embedding both loyal and faulty generals within a single strategic object, this formulation allows every general to be treated as a rational player whose actions are governed by an information-contingent strategy. We thereby introduce the formal machinery needed for the equilibrium analysis in Sections~\ref{sec:on-path-pbne}--\ref{sec:agreement-encoding} and the computations in Section~\ref{sec:computational}, with the aim of characterizing agreement-achieving protocols through an equilibrium refinement.

Throughout, the player set, action sets, and horizon are finite, and terminal utilities are real-valued. Expected payoffs are therefore finite, and best responses to fixed opponents' strategies exist.

\subsection{Definition of the Byzantine game}
\label{subsec:refined-game}

We first specify the components of the game and then describe how its tree unfolds.

\begin{definition}[Byzantine game]
\label{def:refined-game}
\label{def:byzantine-game}
For integers $n\geq 2$ and $0\leq m<n$, the \emph{Byzantine game} is the finite joint-move extensive-form Bayesian game
\begin{equation}
\label{eq:standard-extensive-form}
G^{(n,m)}
=\bigl(N,\mathcal{T},R,\mathcal{M},\rho,\mathbb{G},
        \{\mathcal{I}_i\}_{i\in N},\mathbf{u}\bigr),
\end{equation}
with the following components.
\begin{enumerate}
    \item \emph{Players.} $N=\{0,\dots,n-1\}$, with generic player $G_i$. We write $G_0$ for the commander and $G_1,\dots,G_{n-1}$ for the lieutenants.

    \item \emph{Types.} Each lieutenant's type is its loyalty, $t_i=\ell_i\in\mathcal T_i\coloneqq\{L,F\}$, where a loyal ($L$) player prefers outcomes satisfying IC1 and IC2, and a faulty ($F$) player is a traitor with arbitrary preferences.
    The commander's type additionally records its initial order $v$, i.e. $t_0=(\ell_0,v)\in\mathcal T_0\coloneqq\{L,F\}\times\{0,1\}$.
    We write $t_0=L$ or $t_0=F$ for $\ell_0=L$ or $\ell_0=F$, so that, for every player, $t_i=L$ means that $G_i$ is loyal.
    We assume at most $m$ players are faulty, so the admissible type profiles are $\mathcal T=\mathcal T_m\coloneqq\{\mathbf t\in\prod_{i\in N}\mathcal T_i:f(\mathbf t)\leq m\}$, where $f(\mathbf t)\coloneqq|\{i\in N:t_i=F\}|$ counts the faulty players. Each player observes only their own type, which remains fixed throughout play. Loyalty fixes a player's preferences but not their actions: whether a player follows the protocol is a property of their strategy.

    \item \emph{Horizon.} We fix $R=R(m)\coloneqq m+2$ strategic stages, of which $m+1$ are communication rounds  taking place at stages $r=0,\dots,R-2$. At stage $R-1$, the lieutenants choose their outputs, leading to terminal nodes at depth $R$.

    \item \emph{Messages and actions.} At each communication stage $r$, player $G_i$ fills a fixed, ordered list of message slots indexed by a finite set $B_i^{(r)}$. Each slot identifies a recipient and, where needed, a recursive call\footnote{With one message per recipient, the commander has $n-1$ coordinates, recovering $\{0,1,\bot\}^{n-1}$; a lieutenant reporting only to the other lieutenants has $n-2$. Parallel recursive calls, as in $\mathrm{OM}(2)$, require additional slots: for a lieutenant $G_i$ at round $2$, one may take $B_i^{(2)}=\{(k,j):k,j\in N\setminus\{0,i\},\ k\neq j\}$, where $k$ identifies the intermediate commander and $j$ the recipient.}. In each slot, $G_i$ either sends a binary value, $0$ or $1$, or stays silent, which the recipient observes as the symbol $\bot$. Silence is therefore detectable and cannot be mistaken for a value. The outbound vector of $G_i$ is $\mathbf m_{i\to}^{(r)}\in\mathcal M_i^{(r)}\coloneqq\{0,1,\bot\}^{|B_i^{(r)}|}$. At $r=0$, only the commander sends messages, one to each lieutenant. At later communication stages, the lieutenants send reports to one another. We write $\mathcal M=\{\mathcal M_i^{(r)}\}_{i\in N,\,0\leq r\leq R-2}$. The action set $A_i^{(r)}$ is $\mathcal M_i^{(r)}$ at communication stages and the decision set $\{0,1\}$ for each lieutenant at the final stage $R-1$.

    \item \emph{Prior and initial order.} The common prior $\rho\in\Delta(\mathcal T)$ assigns probabilities to the extended type profiles. Only the commander initially observes $v$. The marginal on loyalty profiles $\boldsymbol\ell$ is $\rho(\boldsymbol\ell)=\sum_{v\in\{0,1\}}\rho((\ell_0,v),\ell_1,\dots,\ell_{n-1})$.\footnote{For a finite set $X$, $\Delta(X)$ denotes the probability simplex on $X$. Including the initial order $v$ in the commander's type $t_0$ as an exogenous private input makes validity well-defined after loyal deviations.}

    \item \emph{Tree and information.} $\mathbb{G}=(\mathcal{X},\mathcal{E})$ is the finite rooted tree constructed in Section~\ref{subsec:game-tree}, with terminal nodes $\mathcal{Z}\subseteq\mathcal{X}$. At each stage, $\mathcal{I}_i$ partitions the nodes according to $G_i$'s own type and sent and received messages. Players have private information: they do not directly observe other players' types or inputs, or messages exchanged between other players. Their own previous actions are remembered.

    \item \emph{Payoffs.} $\mathbf{u}=(u_i)_{i\in N}$ consists of von Neumann--Morgenstern utilities $u_i:\mathcal{Z}\to\mathbb{R}$ satisfying Assumption~\ref{ass:payoff}.
\end{enumerate}

\end{definition}
\begin{assumption}[Payoff structure]
\label{ass:payoff}
For each $i$, the loyal-type utility $u_i$ is determined by whether conditions $\mathbf{IC1}$ and $\mathbf{IC2}$ hold at the terminal node, conditional on the realized type profile. Concretely, there exists $U_i^{\max}:\mathcal{T}\to\mathbb{R}_{>0}$ such that for every $\mathbf{t}\in\mathcal{T}$ with $t_i=L$,
\begin{equation}
\label{eq:Umax}
    u_i(z)\leq U_i^{\max}(\mathbf{t})
    \quad\text{for every }z\in\mathcal{Z}(\mathbf{t}),
\end{equation}
with equality if and only if $z$ satisfies $\mathbf{IC1}\wedge\mathbf{IC2}$, and $u_i(z)=0$ otherwise. Here $\mathcal{Z}(\mathbf{t})\subseteq\mathcal{Z}$ collects all terminal nodes with type profile $\mathbf{t}$, where $t_0$ includes the initial order. The ceiling is independent of that order. For faulty types, $u_i$ may be arbitrary.
\end{assumption}

Assumption~\ref{ass:payoff} is the formal embedding of the agreement objective into the players' incentives. A loyal player is strictly best off when the protocol reaches agreement and indifferent otherwise. The specific shape of $U_i^{\max}$ is immaterial for the payoff-ceiling arguments below, and the normalization $U_i^{\max}\equiv1$ recovers the $\{0,1\}$-indicator payoff of $\mathbf{IC1}\wedge\mathbf{IC2}$. Such payoff representations connect distributed coordination with strategic incentives \citep{Halpern2002}.

The classical assumptions \textbf{A1}--\textbf{A3} of the oral-message model are encoded in these primitives. Messages are delivered without corruption, which ensures \textbf{A1}; sender identities accompany the received coordinates, as required by \textbf{A2}; and silence is recorded by $\bot$, implementing \textbf{A3}. Sender identification does not authenticate the content of a report about another player's message.

\subsection{The game tree}
\label{subsec:game-tree}
\label{subsec:extensive-form}

\begin{figure}[ht!]
\centering
\includegraphics[width=\linewidth]{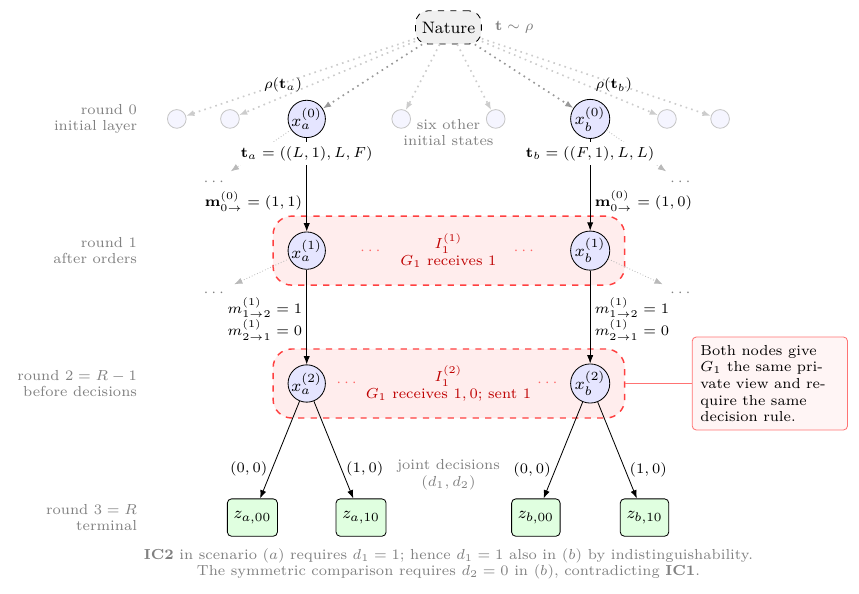}
\caption{Game tree for the three-general impossibility argument
($n=3$, $m=1$).
Rounds proceed from top to bottom, with blue circles for nonterminal round nodes and green boxes for terminal nodes. Below round~$0$, solid edges show feasible joint moves and grey dotted edges indicate omitted continuations. Nature draws $\mathbf{t}\sim\rho$, with one round-$0$ node for each admissible type profile.
In branch~$(a)$, with $\mathbf{t}_a=((L,1),L,F)$, the loyal commander sends $(1,1)$ and the faulty $G_2$ reports $0$ to $G_1$.
In branch~$(b)$, with $\mathbf{t}_b=((F,1),L,L)$, the faulty commander sends $(1,0)$ and the loyal $G_2$ relays $0$. In both branches the loyal lieutenant $G_1$ receives $1$, then sends $1$ and receives $0$.
Therefore, $G_1$ cannot distinguish $x_a^{(r)}$ from $x_b^{(r)}$ for $r=1,2$. Indeed, each pair belongs to the same information set, shown in red, so a deterministic protocol must by definition prescribe the same action at both nodes. Any protocol satisfying validity in $(a)$ must therefore prescribe $d_1=1$ in both branches. The symmetric comparison with a loyal commander sending $0$ forces $d_2=0$ in $(b)$, illustrating the impossibility of achieving agreement.}
\label{fig:game-tree}
\label{fig:gnm-tree}
\end{figure}

We now unfold the tree in Definition~\ref{def:byzantine-game}. Its nodes record the initial state and the progress of communication, while its strategic edges record feasible joint moves. The full construction is illustrated in Figure~\ref{fig:game-tree}.

\begin{definition}[Game tree of $G^{(n,m)}$]
\label{def:game-tree}
\label{def:history}
\label{def:game-node}
The node set $\mathcal{X}$ of $\mathbb{G}=(\mathcal{X},\mathcal{E})$ has the round decomposition
\[
    \mathcal{X}=\{\varnothing\}\sqcup\bigsqcup_{r=0}^{R}\mathcal{X}^{(r)},
    \qquad \mathcal{Z}=\mathcal{X}^{(R)},
\]
where $\varnothing$ is Nature's root and $\mathcal{X}^{(r)}$ is the layer at depth $r$ after Nature's move. The layers are indexed by their round, and the tree is constructed as follows.
\begin{enumerate}
    \item \emph{Root and initial layer.} Nature's root has one successor $(\mathbf{t},\emptyset)$ for each $\mathbf{t}\in\mathcal{T}$, so
    \[
        \mathcal{X}^{(0)}
        =\{(\mathbf{t},\emptyset):\mathbf{t}\in\mathcal{T}\}.
    \]
    The edge into $(\mathbf{t},\emptyset)$ has probability $\rho(\mathbf{t})$. Each player observes only their own initial private information, which may leave several initial nodes possible. The resulting information sets and beliefs are formalized in Section~\ref{subsec:beliefs}.

    \item \emph{Communication and private histories.} At each stage $0\leq r\leq R-2$, the active players choose their outbound vectors simultaneously. Collecting these vectors gives the joint move
    $\mathbf{a}^{(r)}=(\mathbf{m}_{i\to}^{(r)})_{i\in N}$.
    At round $r$, for $0\leq r\leq R-1$, the private inbound and outbound histories of $G_i$ are the ordered transcripts
    \begin{align}
        \mathbf{h}^{(r)}_{\to i}
        &:= \bigl(\mathbf{m}^{(k)}_{\to i}\bigr)_{k=0}^{r-1},
        \\
        \mathbf{h}^{(r)}_{i\to}
        &:= \bigl(\mathbf{m}^{(k)}_{i\to}\bigr)_{k=0}^{r-1}.
    \end{align}

    Here, $\mathbf m_{\to i}^{(k)}\coloneqq\bigl(m_{j\to i}^{(k)}\bigr)_{j\neq i}$ collects everything $G_i$ receives at stage $k$, where $m_{j\to i}^{(k)}$ lists the slots of $G_j$ addressed to $G_i$ in their prescribed order. It is empty when $G_j$ has no such slot, as for the commander after stage $0$.

    The global message history is
    $\mathbf{h}^{(r)}=(\mathbf{h}_{\to i}^{(r)})_{i\in N}$.
    Up to rearranging the sent coordinates into inbound transcripts, its space is
    \begin{equation}
    \label{eq:history-space}
        \mathcal{H}^{(0)}=\{\emptyset\},\qquad
        \mathcal{H}^{(r)}\simeq
        \prod_{k=0}^{r-1}\prod_{i\in N}\mathcal{M}_i^{(k)}
        \quad(1\leq r\leq R-1).
    \end{equation}

    \item \emph{Nodes and transitions.} A node $x^{(r)}$ at round $r$ is the tuple
    \begin{equation}
    \label{eq:game-node}
        x^{(r)}=(\mathbf{t},\mathbf{h}^{(r)})
        \in\mathcal{X}^{(r)}
        \simeq\mathcal{T}\times\mathcal{H}^{(r)},
        \qquad 0\leq r\leq R-1.
    \end{equation}
    Each communication edge $(x^{(r)},x^{(r+1)})\in\mathcal{E}$ is labelled by a feasible joint move $\mathbf{a}^{(r)}$ and appends its messages to the history, i.e. $\mathbf{h}^{(r+1)}=(\mathbf{h}^{(r)},\mathbf{a}^{(r)})$.

    \item \emph{Final decisions and payoffs.} At stage $R-1$, each lieutenant simultaneously chooses $d_i\in\{0,1\}$. The joint decision $\mathbf{d}=(d_1,\dots,d_{n-1})$ leads to the terminal node
    \[
        z=(\mathbf{t},\mathbf{h}^{(R-1)},\mathbf{d})\in\mathcal{Z}
        =\mathcal{X}^{(R)}.
    \]
    At $z$, $\mathbf{IC1}$ requires $d_i=d_j$ for all loyal lieutenants $i,j$, and $\mathbf{IC2}$ requires $d_i=v$ for every loyal lieutenant if $t_0=L$, where $v$ is the order contained in $t_0$. Each terminal node $z$ carries the payoff $u_i(z)$ of player $G_i$, as specified in Assumption~\ref{ass:payoff}.
\end{enumerate}
\end{definition}

\begin{remark}
\label{rem}
The joint-move tree is shorthand for a standard extensive form with one mover at each node. Active players may be placed in any fixed order within each stage, with information sets preventing them from observing earlier same-stage actions and all messages delivered after the last move. This preserves their available information and feasible strategies, so the two representations induce the same distributions over terminal outcomes and the same payoffs.
\end{remark}

\subsection{Solving the game: information, beliefs, and updating}
\label{subsec:beliefs}

Solving $G^{(n,m)}$ means finding strategies that are sequentially rational under consistent beliefs. To make this precise, we specify what each player observes (information sets), a belief over what they do not (the belief system), and a rule for updating the belief as messages arrive (the Bayesian filter). Section~\ref{subsec:bellman} then introduces a backward-induction procedure for computing optimal continuation strategies from these beliefs. Figure~\ref{fig:solve-game} summarizes both mechanisms.

\begin{definition}[Information set]
\label{def:infoset}
For two round-$r$ nodes $x=(\mathbf{t},\mathbf{h}^{(r)})$ and $\tilde x=(\tilde{\mathbf{t}},\tilde{\mathbf{h}}^{(r)})$, define
\begin{equation}
\label{eq:infoset}
 x\sim_i^{(r)}\tilde x
 \quad\Longleftrightarrow\quad
 (t_i,\mathbf{h}_{\to i}^{(r)},\mathbf{h}_{i\to}^{(r)})
 =
 (\tilde t_i,\tilde{\mathbf{h}}_{\to i}^{(r)},\tilde{\mathbf{h}}_{i\to}^{(r)}).
\end{equation}

In words, two nodes are equivalent for $G_i$ when they agree on its private view, namely the type, inbound transcript and outbound transcript of $G_i$. The resulting equivalence classes form the information partition $\mathcal{I}_i^{(r)}\coloneqq\mathcal{X}^{(r)}/\!\sim_i^{(r)}$ of $G_i$ at round $r$, and the class containing $x$ is the \emph{information set} $I_i^{(r)}(x)$ of $G_i$ at $x$.\footnote{We write $I_i^{(r)}$ when the node is understood.} Nodes that differ only in what $G_i$ never observes, such as another player's type or messages exchanged between other players, therefore belong to the same information set.
We denote by $A_i^{(r)}(I)$ the actions available to $G_i$ at $I\in\mathcal I_i^{(r)}$.
\end{definition}

\begin{subdefinition}[Observation map]
\label{def:observation-map}
The information partition induces the observation map $\Pi_i^{(r)}:\mathcal{X}^{(r)}\to\mathcal{I}_i^{(r)}$ given by $\Pi_i^{(r)}(x)\coloneqq I_i^{(r)}(x)$.
\end{subdefinition}

\begin{lemma}[Perfect recall]
\label{lem:perfect-recall}
The extensive-form game $G^{(n,m)}$ has perfect recall. Indeed, $G_i$'s private view records their type, every message they have received, and every action they have previously taken, so two nodes in the same information set induce the same sequence of prior information sets and own actions.
\end{lemma}

To evaluate the nodes compatible with their private observations, each player $G_i$ holds a belief $\pi_i^{(r)}$, i.e., a probability distribution over the indistinguishable nodes in their information set $I_i^{(r)}$. This belief captures their residual uncertainty and allows players to evaluate actions without knowing the true node. Collectively, these beliefs form the belief system.

\begin{definition}[Belief system]
\label{def:belief-system}
A \emph{belief system} for $G^{(n,m)}$ assigns, to every player $G_i$, at each round $0\leq r\leq R$ and information set $I_i^{(r)}\in\mathcal I_i^{(r)}$, a probability distribution
\begin{equation}
    \pi_i^{(r)}(\cdot\mid I_i^{(r)})\in\Delta(I_i^{(r)}).
\end{equation}
The collection of these distributions is denoted by $\pi$.
\end{definition}

While a belief describes how a player evaluates the nodes consistent with their observations, a strategy specifies how they act in response to that information. Since nodes in the same information set are indistinguishable to $G_i$, they must induce the same action distribution.

\begin{definition}[Strategy profile]
\label{def:strategy-profile}
A \emph{strategy profile} is a collection $\sigma=\{\sigma_i^{(r)}\}_{i\in N,\ 0\leq r<R}$, where
$\sigma_i^{(r)}(\cdot\mid I_i^{(r)})\in\Delta(A_i^{(r)}(I_i^{(r)}))$ is the mixed action distribution of player $G_i$ at information set $I_i^{(r)}$.
\end{definition}

\begin{definition}[Pure strategy]
\label{def:pure-strategy}
A strategy is \emph{pure} if it prescribes one deterministic action $a_i^{(r)}\in A_i^{(r)}(I_i^{(r)})$ at every information set. In this case, we write $\sigma_i^{(r)}(I_i^{(r)})=a_i^{(r)}$ directly.
\end{definition}

\begin{remark}
\label{rem:terminal-decision}
At $r=R-1$, the feasible action set $A_{i}^{(r)}$ of each lieutenant is $\{0,1\}$. A pure terminal decision is therefore a map $\alpha_i:\mathcal I_i^{(R-1)}\to\{0,1\}$ assigning one output value to each such information set.
\end{remark}

\begin{definition}[Assessment]
An \emph{assessment} is a strategy--belief pair $(\sigma,\pi)$.
\end{definition}

The node structure gives Markovian transitions, which allow beliefs to be updated recursively: the belief at round $r-1$ is first propagated through the round-$r$ transition and then conditioned on the player's new private observations at $r$.

\begin{lemma}[Markovianity]
\label{lem:markov-informal}
When the current node is taken as the state of the game, the evolution of
$G^{(n,m)}$ is Markovian. Formally, given $x^{(r)}=(\mathbf t,\mathbf h^{(r)})$ and the joint action $\mathbf a^{(r)}$, the successor is obtained by appending the messages to the history for $r\leq R-2$, or recording the final decisions for $r=R-1$, and does not depend on any earlier node.
\end{lemma}

\begin{definition}[On-path and off-path information sets]
    An information set $I$ is \emph{on path} if it is reached with positive probability under $\rho$ and $\sigma$, and \emph{off path} otherwise.
\end{definition}

\begin{lemma}[Belief update equations]
\label{lem:belief-update}
Fix a strategy profile $\sigma$. For every round $1\leq r\leq R$, let $I_i^{(r-1)}$ be an on-path information set, with associated belief $\pi_{i}^{(r-1)}$. Player $G_i$'s predicted belief over $\mathcal X^{(r)}$ is
\begin{equation}
\label{eq:belief-prediction}
\widehat{\pi}_i^{(r)}
\bigl(x^{(r)}\mid I_i^{(r-1)}\bigr)
=
\sum_{x^{(r-1)}\in I_i^{(r-1)}}
\mathbb{P}_{\sigma}
\bigl(x^{(r)}\mid x^{(r-1)}\bigr)
\pi_i^{(r-1)}
\bigl(x^{(r-1)}\mid I_i^{(r-1)}\bigr).
\end{equation}
For every successor information set $I_i^{(r)}$, whenever the denominator below is positive, Bayes' rule gives,
\begin{equation}
\label{eq:belief-update}
\pi_i^{(r)}
\bigl(x^{(r)}\mid I_i^{(r)}\bigr)
=
\frac{
\widehat{\pi}_i^{(r)}
\bigl(x^{(r)}\mid I_i^{(r-1)}\bigr)
}{
\displaystyle
\sum_{x'^{(r)}\in I_i^{(r)}}
\widehat{\pi}_i^{(r)}
\bigl(x'^{(r)}\mid I_i^{(r-1)}\bigr)
}
,\qquad x^{(r)}\in I_i^{(r)}.
\end{equation}
The recursion is initialized after Nature's move by
\[
\pi_i^{(0)}(\mathbf{t},\emptyset\mid t_i)
=
\rho(\mathbf{t}\mid t_i),
\]
which is well defined whenever $G_i$'s own type has positive prior probability, i.e. $\rho(t_i)>0$.
\end{lemma}

\begin{proof}
Equation~\eqref{eq:belief-prediction} follows from the law of total
probability and Lemma~\ref{lem:markov-informal}: the previous posterior is
propagated through the transition induced by $\sigma$. Lemma \ref{lem:perfect-recall} makes the predecessor information set recoverable from $I_i^{(r)}$. The new private view, including the player's own realized action,
selects the successor nodes in $I_i^{(r)}$, so Bayes' rule restricts the
predicted distribution to this information set and renormalizes it, yielding
Eq.~\eqref{eq:belief-update}. If the denominator is zero, the information set
is off path and Bayes' rule does not determine
$\pi_i^{(r)}(\cdot\mid I_i^{(r)})$.
\end{proof}

\subsection{Continuation values and solution cost}
\label{subsec:bellman}%
\label{subsec:bayes-dp}%
We now use the computed beliefs to compare feasible continuations and determine optimal actions.
Fix an assessment $(\sigma,\pi)$, a player $G_i$, and an information set
$I\in\mathcal{I}_i^{(r)}$. Let $\Sigma_i(I)$ denote the continuation
strategies available to $G_i$ from $I$ onward.

\begin{definition}[Continuation values]
\label{def:continuation-value}
The value of continuing from $I$ and the value of choosing
$a_i\in A_i^{(r)}(I)$ first are, respectively,
\begin{align}
V_i^{(r)}(I)
&\coloneqq
\max_{\tau_i\in\Sigma_i(I)}
\sum_{x\in I}\pi_i^{(r)}(x\mid I)
\sum_{z\in\mathcal{Z}}
\mathbb{P}_{\tau_i,\sigma_{-i}}(z\mid x)u_i(z),
\label{eq:continuation-value}\\
Q_i^{(r)}(I,a_i)
&\coloneqq
\max_{\substack{\tau_i\in\Sigma_i(I)\\ \tau_i(I)=a_i}}
\sum_{x\in I}\pi_i^{(r)}(x\mid I)
\sum_{z\in\mathcal{Z}}
\mathbb{P}_{\tau_i,\sigma_{-i}}(z\mid x)u_i(z).
\label{eq:Q-definition}
\end{align}
Both values are evaluated under the local belief
$\pi_i^{(r)}(\cdot\mid I)$ and the other players' continuation strategy
$\sigma_{-i}$, which are suppressed from the notation. The outer sum
averages over the current nodes that $G_i$ considers possible, while the
inner sum averages over the terminal nodes generated by $\tau_i$ and
$\sigma_{-i}$. Thus, $Q_i^{(r)}$ fixes the current action and optimizes only
subsequent choices, whereas $V_i^{(r)}$ optimizes the entire continuation.
Consequently,
\[
V_i^{(r)}(I)
=
\max_{a_i\in A_i^{(r)}(I)}Q_i^{(r)}(I,a_i).
\]
For a different belief $\mu\in\Delta(I)$, we write $V_i^{(r)}(I;\mu)$ and $Q_i^{(r)}(I,a_i;\mu)$ for the same expressions with $\pi_i^{(r)}(\cdot\mid I)$ replaced by $\mu$.
\end{definition}

\begin{theorem}[Backward-induction representation]
\label{thm:bellman}
In the finite game $G^{(n,m)}$, the continuation values in
Definition~\ref{def:continuation-value} can be computed by backward
induction.
\end{theorem}

\begin{corollary}[Existence of a pure best response]
\label{lem:pure-best-response}
At every non-terminal information set, some pure action attains the highest continuation value. For any starting information set and belief, backward induction yields a pure best-response continuation strategy by selecting a maximizing action at each successor information set and updated belief.
\end{corollary}

\begin{proof}[Proof of Theorem~\ref{thm:bellman} and
Corollary~\ref{lem:pure-best-response}]
At a terminal information set $
J\subseteq\mathcal Z=\mathcal X^{(R)}$ and for a belief $\mu$,
\begin{equation}
\label{eq:terminal-value}
V_i^{(R)}(J;\mu)
=
\sum_{z\in J}\mu(z)u_i(z).
\end{equation}
Now fix an information set $I\in\mathcal{I}_i^{(r)}$ with $r<R$, such that $\mu\in\Delta(I)$, and an
action $a_i\in A_i^{(r)}(I)$. For each successor information set $J$, define
\begin{equation}
\label{eq:successor-probability}
p(J\mid I,\mu,a_i)
=
\sum_{x\in I}\mu(x)
\sum_{x'\in J}\mathbb{P}_{\sigma_{-i}}(x'\mid x,a_i),
\end{equation}
where $\mathbb P_{\sigma_{-i}}(\cdot\mid x,a_i)$ is the transition law with $G_i$'s action fixed at $a_i$ and the other players using $\sigma_{-i}$.
Whenever $p(J\mid I,\mu,a_i)>0$, the induced posterior is
\begin{equation}
\label{eq:controlled-posterior}
\mu_{J,a_i}(x')
=
\frac{\sum_{x\in I}\mu(x)\mathbb P_{\sigma_{-i}}(x'\mid x,a_i)}
{p(J\mid I,\mu,a_i)},
\qquad x'\in J.
\end{equation}
by the update rule in Lemma~\ref{lem:belief-update} with the player's action fixed and starting belief $\mu$. At an off-path successor, $\mu_{J,a_i}$ need not coincide with the assessment's specified belief. Perfect recall ensures that successor information sets retain the preceding private view and own action, so their continuation plans can be combined.

Conditioning on the next information set
and averaging over its possible realizations yields
\begin{equation}
\label{eq:bellman-Q}
Q_i^{(r)}(I,a_i;\mu)
=
\sum_{J\in\mathcal{I}_i^{(r+1)}}
p(J\mid I,\mu,a_i)V_i^{(r+1)}(J;\mu_{J,a_i}),
\end{equation}
where the posterior is immaterial when $p(J\mid I,\mu,a_i)=0$. Hence,
\begin{equation}
\label{eq:bellman-V}
V_i^{(r)}(I;\mu)
=
\max_{a_i\in A_i^{(r)}(I)}Q_i^{(r)}(I,a_i;\mu).
\end{equation}
Starting from the terminal values and iterating these equations backward
computes all continuation values for any given starting belief. Because the horizon and every feasible
action set are finite, each maximum is attained, implying that randomization cannot improve on a maximizing pure action.
Selecting such actions at the recursively induced posteriors therefore yields a pure best-response continuation strategy, thus proving Corollary~\ref{lem:pure-best-response}.

Setting $\mu=\pi_i^{(r)}(\cdot\mid I)$ recovers the values in Definition~\ref{def:continuation-value}, which enter the sequential-rationality condition of Definition~\ref{def:pbne}. The general belief $\mu$ is needed only inside the recursion, because the posterior $\mu_{J,a_i}$ at a successor $J$ can differ from the belief that the assessment specifies at $J$, for instance when $J$ is reached only after a deviation by $G_i$.
\end{proof}

\begin{remark}[Cost of exact solution]
\label{rem:exact-solution-cost}
Backward induction is polynomial in the tree size, but the tree is
exponential:
\[
|\mathcal{T}_m|=2\sum_{k=0}^{m}\binom{n}{k},
\qquad
|\mathcal{H}^{(r)}|=3^{\sum_{k=0}^{r-1}\sum_{i\in N}|B_i^{(k)}|}
\quad, \text{ for }0\leq r\leq R-1.
\]
Exact enumeration is therefore practical only for small instances.
\end{remark}

\begin{remark}[Byzantine game as a POMDP]
    With opponents' strategies fixed, each player's continuation problem is a finite-horizon partially observable Markov decision process (POMDP). In this setting, the node represents the hidden state, the player's action is the control, and its private view is the observation. Lemma \ref{lem:belief-update} is the Bayesian filter which supplies the belief state \citep{sarkka2013bayesian}, and the optimal continuation is computed using Bellman's backward recursion \citep{kaelbling1998planning,krishnamurthy2015structural}. A detailed development of the game-to-POMDP embedding is given in \citet{Biagi2026}.
\end{remark}

\figureSolveGame

With the framework of this section in place,
Section~\ref{sec:on-path-pbne} asks whether the classical protocol
$\mathrm{OM}(m)$, viewed as a strategy profile in $G^{(n,m)}$, is an
equilibrium. Section~\ref{sec:sequential-equilibrium} addresses the
consistency of off-path beliefs. Section~\ref{sec:agreement-encoding} then
shows that the equilibrium concept characterizes the agreement-achieving
protocols exactly.

\section{Oral Messages as an On-Path Perfect Bayesian Equilibrium}
\label{sec:on-path-pbne}

In this section, we ask whether the recursive oral-message protocol $\mathrm{OM}(m)$ from Section~\ref{sec:bgp-preliminaries} constitutes an equilibrium strategy profile in the Byzantine game $G^{(n,m)}$ defined in Section~\ref{sec:framework}.
The answer is affirmative on the trajectories prescribed by the protocol, and the argument generalizes to any deterministic protocol satisfying the interactive consistency conditions of Definition~\ref{def:BGP}.

A subtlety arises off path. The classical statement of $\mathrm{OM}(m)$ specifies what loyal players do on every transcript reachable under the protocol, but not how they respond to a transcript that could arise \textit{off-path}, e.g., after a loyal malfunction. Perfect Bayesian Nash equilibrium (PBNE), on the other hand, requires sequential rationality at every information set, including those off the equilibrium path. We therefore establish the weaker notion of \emph{on-path} PBNE here and defer the off-path completion to Section~\ref{sec:sequential-equilibrium}.

\subsection{Perfect Bayesian equilibrium and best-response existence}
\label{subsec:pbne}

\begin{definition}[Perfect Bayesian Nash equilibrium]
\label{def:pbne}
An assessment $(\sigma,\pi)$ for $G^{(n,m)}$ is a \emph{perfect Bayesian Nash equilibrium} if it satisfies:
\begin{enumerate}
    \item \textbf{Sequential rationality.} For every player $G_i$, round $0\leq r<R$, and information set $I_i^{(r)}$, the continuation prescribed by $\sigma_i$ attains $V_i^{(r)}(I_i^{(r)})$. In particular, the distribution $\sigma_i^{(r)}(\cdot\mid I_i^{(r)})$ assigns positive probability only to actions in
    \[
    \mathop{\mathrm{arg\,max}}\limits_{a_i^{(r)}\in A_i^{(r)}(I_i^{(r)})}
    Q_i^{(r)}\bigl(I_i^{(r)},a_i^{(r)}\bigr),
    \]
    where the current belief and the other players' continuation strategy are suppressed as in Definition~\ref{def:continuation-value}.
    \item \textbf{On-path Bayesian consistency.} At every on-path information set, beliefs are computed from $\sigma$ using the Bayesian filter of Lemma~\ref{lem:belief-update}.
\end{enumerate}
Sequential rationality determines optimal actions given the player's current belief, whereas Bayesian consistency requires that the belief obeys Bayes' rule, whenever the information set is reached with positive probability.
\end{definition}

\begin{definition}[On-path PBNE]
If sequential rationality is imposed only at information sets reached with positive probability under $\sigma$, the assessment is called an \emph{on-path PBNE}.
\end{definition}

Since $\mathrm{OM}(m)$ prescribes actions only for loyal types, constructing a candidate on-path PBNE of $G^{(n,m)}$ requires additionally specifying how faulty types play. Once the loyal strategies are fixed, we can always complete the profile with faulty strategies that are sequentially rational on path.

\begin{lemma}[Faulty-strategy completion]
\label{lem:faulty-completion}
Fix the loyal strategy profile $\sigma_L$ at all loyal information sets in $G^{(n,m)}$. The game among the faulty types obtained by fixing $\sigma_L$ is finite and has perfect recall (Lemma~\ref{lem:perfect-recall}), so it admits a Nash equilibrium $\sigma_F^\star$ in behavior strategies. Under $(\sigma_L,\sigma_F^\star)$ every faulty type is sequentially rational at each of its on-path information sets, as defined in Definition~\ref{def:pbne}. We call any such $\sigma_F^\star$ a \emph{faulty-strategy completion}.
\end{lemma}

\begin{proof}
With $\sigma_L$ fixed, the remaining finite game among the faulty types has a mixed Nash equilibrium in strategic-form strategies \citep{Nash1950}. Since $G^{(n,m)}$ has perfect recall by Lemma~\ref{lem:perfect-recall}, Kuhn's theorem \citep[Proposition~214.1]{OsborneRubinstein1994} gives a realization-equivalent equilibrium $\sigma_F^\star$ in behavior strategies.

Suppose that a faulty type were not sequentially rational at an on-path information set. Replacing its continuation from that information set by a strictly better one would increase its expected payoff, because the information set is reached with positive probability. This contradicts the best-response property of $\sigma_F^\star$. Hence every faulty type is sequentially rational at each of its on-path information sets.
\end{proof}

The completion need not be unique or follow $\mathrm{OM}(m)$, and it may depend on the faulty players' utilities. Its precise form does not affect the loyal-player analysis, which holds for any fixed completion.

\subsection{The protocol-induced assessment}
\label{subsec:om-assessment}

We now encode $\mathrm{OM}(m)$ as an assessment $(\sigma^{\mathrm{OM}},\pi^{\mathrm{OM}})$ of $G^{(n,m)}$, thereby translating the classical protocol into our proposed game-theoretic framework. The strategy profile $\sigma^{\mathrm{OM}}$ implements the on-path protocol, while the belief system $\pi^{\mathrm{OM}}$ records the uncertainty induced by the observed histories. %

\begin{definition}[$\mathrm{OM}(m)$-induced assessment]
\label{def:om-assessment}
Assume $n>3m$. The assessment $(\sigma^{\mathrm{OM}},\pi^{\mathrm{OM}})$ of $G^{(n,m)}$
induced by $\mathrm{OM}(m)$ is defined as follows.
\begin{enumerate}
    \item \emph{Loyal strategy.}
    Each loyal type follows $\mathrm{OM}(m)$ (Definition~\ref{def:OM}) at every on-path information set: at communication rounds $0\leq r\leq R(m)-2$, they send their respective prescribed message vector, and at $r=R(m)-1$ they output their respective prescribed majority value.
    Loyal actions at off-path information sets are unrestricted.

    \item \emph{Faulty strategy.}
    Each faulty type plays a fixed faulty-strategy completion $\sigma_F^\star$
    from Lemma~\ref{lem:faulty-completion}.

    \item \emph{Beliefs.}
    At each on-path information set, $\pi^{\mathrm{OM}}$ is the Bayesian update
    of the prior $\rho$ under $\sigma^{\mathrm{OM}}$
    (Lemma~\ref{lem:belief-update}). Beliefs at off-path information sets are
    unrestricted.
\end{enumerate}
\end{definition}

Thus, the induced assessment is fully specified, but only its on-path prescriptions are restricted at this stage. Section~\ref{sec:sequential-equilibrium} will replace the arbitrary off-path choices by a consistent recovery rule.

\subsection{On-path sequential rationality of \texorpdfstring{$\mathrm{OM}(m)$}{OM(m)}}
\label{subsec:onpath-sr-om}

This subsection establishes the loyal component of the on-path PBNE property: under $\mathrm{OM}(m)$, every loyal player is sequentially rational at each on-path information set. The key difficulty is that sequential rationality is expressed through the information-set $Q$-values of Eq.~\eqref{eq:Q-definition}, whereas the correctness guarantee of $\mathrm{OM}(m)$ in Theorem~\ref{thm:OM-correct} applies to individual executions, and hence to individual nodes. Therefore, Definition~\ref{def:terminal-payoff} introduces the payoff from continuing at a fixed node and Lemma~\ref{lem:nodewise-om} shows that following $\mathrm{OM}(m)$ maximizes this payoff at every on-path node.
Lemma~\ref{lem:q-realization} expresses the corresponding $Q$-value as the belief-weighted average of these node-level payoffs. Averaging the node-wise inequality then yields Theorem~\ref{thm:onpath-sr-om}.

Combining this loyal sequential rationality with the faulty-strategy completion of Lemma~\ref{lem:faulty-completion} and the on-path belief consistency of Lemma~\ref{lem:belief-update} gives the on-path PBNE stated in Corollary~\ref{cor:om-onpath-pbne}. Sequential rationality at off-path information sets is deferred to Section~\ref{sec:sequential-equilibrium}.

Readers interested only in the main conclusion may proceed directly to Theorem~\ref{thm:onpath-sr-om} and Corollary~\ref{cor:om-onpath-pbne}; Definition~\ref{def:terminal-payoff} and Lemmas~\ref{lem:nodewise-om} and~\ref{lem:q-realization} provide the proof machinery.

To apply the correctness of $\mathrm{OM}(m)$ node by node, we define the payoff from a fixed continuation at a single node, rather than at an information set.

\begin{definition}[Node-contingent continuation payoff]
\label{def:terminal-payoff}

Fix a player $G_i$, a round $r<R(m)$, and an information set $I_i^{(r)}$. For a node $x^{(r)}\in I_i^{(r)}$, a continuation strategy $\tau_i$ of $G_i$, and $\sigma_{-i}$ of the other players, the expected terminal payoff when play starts at $x^{(r)}$ is
\begin{equation}
\label{eq:node-continuation-payoff}
U_i\bigl(x^{(r)};\tau_i,\sigma_{-i}\bigr)
\coloneqq
\sum_{z\in\mathcal{Z}}
\mathbb{P}_{\tau_i,\sigma_{-i}}
\bigl(z\mid x^{(r)}\bigr)u_i(z).
\end{equation}
\end{definition}
It differs from the $Q$-value of Eq.~\eqref{eq:Q-definition} in two respects. It is anchored at a single node rather than at an information set, and it scores a fixed continuation rather than the best continuation beginning with a prescribed action.

\begin{lemma}[Node-wise optimality of $\mathrm{OM}(m)$]
\label{lem:nodewise-om}
Assume $n>3m$. Fix a loyal player $G_i$, a round $r<R(m)$, and an on-path information set $I_i^{(r)}$. Let $\widehat{\tau}_i^{\,\mathrm{OM}}$ denote the continuation of $\sigma_i^{\mathrm{OM}}$ from $I_i^{(r)}$. Then, for every $x^{(r)}\in I_i^{(r)}$ with
$\pi_i^{\mathrm{OM}}(x^{(r)}\mid I_i^{(r)})>0$
and every feasible continuation $\tau_i$,
\begin{equation}
\label{eq:nodewise-om}
U_i\bigl(x^{(r)};
\widehat{\tau}_i^{\,\mathrm{OM}},
\sigma_{-i}^{\mathrm{OM}}\bigr)
\ge
U_i\bigl(x^{(r)};
\tau_i,
\sigma_{-i}^{\mathrm{OM}}\bigr).
\end{equation}
\end{lemma}

\begin{proof}
Fix a node $x^{(r)}\in I_i^{(r)}$ with
$\pi_i^{\mathrm{OM}(m)}(x^{(r)}\mid I_i^{(r)})>0$.
Because the node has positive on-path belief, every loyal player has followed $\mathrm{OM}(m)$ along the path to $x^{(r)}$, and its type profile $\mathbf{t}(x^{(r)})$ contains at most $m$ faulty players.

Under $(\widehat{\tau}_i^{\,\mathrm{OM}},\sigma_{-i}^{\mathrm{OM}(m)})$, every positive-probability continuation remains on path, so every loyal player continues to follow the protocol, while the faulty players may behave arbitrarily. Since $n>3m$, Theorem~\ref{thm:OM-correct} implies that every terminal node reached with positive probability satisfies $\mathbf{IC1}\wedge\mathbf{IC2}$. Assumption~\ref{ass:payoff} therefore gives
\begin{equation}
U_i\bigl(x^{(r)};\widehat{\tau}_i^{\,\mathrm{OM}},
\sigma_{-i}^{\mathrm{OM}(m)}\bigr)
=U_i^{\max}\bigl(\mathbf{t}(x^{(r)})\bigr).
\end{equation}
The type profile is already fixed at $x^{(r)}$, and every possible terminal payoff under an alternative continuation $\tau_i$ is at most the same value. Taking expectations gives Eq.~\eqref{eq:nodewise-om}.
\end{proof}

Next, we lift the node-wise comparison to the information set. The player evaluates an action before knowing which node in \(I_i^{(r)}\) is the realized one, so the relevant utility is the belief-weighted average of the node-level continuation payoffs.

\begin{lemma}[$Q$-values as maximal expected continuation payoffs]
\label{lem:q-realization}
Fix an assessment $(\sigma,\pi)$, a player $G_i$, a round $0\leq r<R(m)$, an information set $I_i^{(r)}$, and an action
$a_i^{(r)}\in A_i^{(r)}(I_i^{(r)})$. For every feasible continuation strategy
$\tau_i^{(I,a)}$ satisfying
$\tau_i^{(I,a)}(I_i^{(r)})=a_i^{(r)}$,
\begin{align}
\label{eq:q-realization}
Q_i^{(r)}\bigl(I_i^{(r)},a_i^{(r)}\bigr)
&\ge
\sum_{x^{(r)}\in I_i^{(r)}}  \pi_i^{(r)}\bigl(x^{(r)}\mid I_i^{(r)}\bigr)
U_i\bigl(x^{(r)};\tau_i^{(I,a)},
\sigma_{-i}\bigr),
\end{align}
with equality for a maximizing continuation strategy.
\end{lemma}

\begin{proof}
By Definitions~\ref{def:continuation-value} and~\ref{def:terminal-payoff}, the right-hand side of Eq.~\eqref{eq:q-realization} is the objective defining $Q_i^{(r)}$, evaluated at the feasible continuation $\tau_i^{(I,a)}$. It is therefore no larger than the maximum. Corollary~\ref{lem:pure-best-response}, applied after fixing the initial action, ensures that this maximum is attained, giving the equality case.
\end{proof}

Averaging the node-level optimality of Lemma~\ref{lem:nodewise-om} over the belief, and then using Lemma~\ref{lem:q-realization}, gives the sequential rationality of the loyal prescription.

\begin{theorem}[On-path sequential rationality of $\mathrm{OM}(m)$]
\label{thm:onpath-sr-om}
Fix $n,m\in\mathbb{N}$ with $n>3m$ and consider the assessment $(\sigma^{\mathrm{OM}},\pi^{\mathrm{OM}})$ of Definition~\ref{def:om-assessment}. For every loyal player $G_i$, round $0\leq r<R(m)$, and on-path information set $I_i^{(r)}$, the prescribed continuation attains $V_i^{(r)}(I_i^{(r)})$. In particular,
\begin{equation}
\label{eq:om-onpath-best-response}
\sigma_i^{\mathrm{OM}}\bigl(I_i^{(r)}\bigr)
\in
\arg\max_{a_i^{(r)}\in A_i^{(r)}(I_i^{(r)})}
Q_i^{(r)}\bigl(I_i^{(r)},a_i^{(r)}\bigr).
\end{equation}
\end{theorem}

\begin{proof}
We evaluate values and beliefs under $(\sigma^{\mathrm{OM}},\pi^{\mathrm{OM}})$. Fix a loyal player $G_i$, an on-path information set $I_i^{(r)}$, and a feasible action $a_i^{(r)}$. By Lemma~\ref{lem:q-realization}, there is a maximizing continuation $\tau_i^{\star,(I,a)}$ beginning with $a_i^{(r)}$. Let $\widehat{\tau}_i^{\,\mathrm{OM}}$ be the protocol continuation and write
$a_i^{\mathrm{OM}}=\sigma_i^{\mathrm{OM}}(I_i^{(r)})$.

Lemma~\ref{lem:nodewise-om} applies at every node assigned positive belief. Averaging its inequality over $\pi_i^{(r)}(\cdot\mid I_i^{(r)})$ and using the equality case of Lemma~\ref{lem:q-realization} shows that the expected payoff from the protocol continuation is at least $Q_i^{(r)}(I_i^{(r)},a_i^{(r)})$. Since $\widehat{\tau}_i^{\,\mathrm{OM}}$ is feasible and begins with $a_i^{\mathrm{OM}}$, the inequality case of Lemma~\ref{lem:q-realization} shows that this expected payoff is at most $Q_i^{(r)}(I_i^{(r)},a_i^{\mathrm{OM}})$. Hence
\begin{equation}
Q_i^{(r)}\bigl(I_i^{(r)},a_i^{\mathrm{OM}}\bigr)
\ge Q_i^{(r)}\bigl(I_i^{(r)},a_i^{(r)}\bigr)
\end{equation}
for every feasible $a_i^{(r)}$. Taking $a_i^{(r)}=a_i^{\mathrm{OM}}$ in the same comparison shows that the expected utility of $\widehat{\tau}_i^{\,\mathrm{OM}}$ equals $Q_i^{(r)}(I_i^{(r)},a_i^{\mathrm{OM}})=V_i^{(r)}(I_i^{(r)})$.
\end{proof}

Thus, the action prescribed by $\mathrm{OM}(m)$ maximizes the loyal player's expected continuation payoff at every on-path information set. In particular, no loyal player has a profitable one-shot deviation on path.

\begin{corollary}[OM($m$) is an on-path PBNE]
\label{cor:om-onpath-pbne}
Under the hypotheses of Theorem~\ref{thm:onpath-sr-om}, the assessment $(\sigma^{\mathrm{OM}},\pi^{\mathrm{OM}})$ is an on-path PBNE of $G^{(n,m)}$.
\end{corollary}

\begin{proof}
Loyal sequential rationality follows from Theorem~\ref{thm:onpath-sr-om}, faulty sequential rationality from Lemma~\ref{lem:faulty-completion}, and on-path Bayesian consistency from Lemma~\ref{lem:belief-update}. These are exactly the requirements of Definition~\ref{def:pbne}, with sequential rationality restricted to on-path information sets.
\end{proof}

\subsection{From OM to agreement-achieving protocols}
\label{subsec:general-protocols}

The preceding argument did not use any special property of $\mathrm{OM}(m)$ beyond its correctness. It used only that loyal players follow a deterministic prescription and that, against every behavior of the faulty players, the induced terminal outcomes satisfy $\mathbf{IC1}\wedge\mathbf{IC2}$. We therefore record the same equilibrium implication for any deterministic agreement-achieving protocol.

\begin{definition}[Protocol-encoded assessment]
\label{def:protocol-encoding}
Fix $G^{(n,m)}$ and let $\mathcal{P}$ be a deterministic protocol with at most $R(m)-1$ communication rounds, using the available message slots and each player's private information.
The \emph{protocol-encoded assessment} $(\sigma^{\mathcal{P}},\pi^{\mathcal{P}})$ is obtained as in Definition~\ref{def:om-assessment}, with the loyal prescription of $\mathrm{OM}(m)$ replaced by that of $\mathcal{P}$. At on-path information sets, beliefs are computed from $\rho$ and $\sigma^{\mathcal{P}}$ using Lemma~\ref{lem:belief-update}. We write $(\widetilde{\sigma}^{\mathcal{P}},\widetilde{\pi}^{\mathcal{P}})$ for any full off-path completion that agrees with $(\sigma^{\mathcal{P}},\pi^{\mathcal{P}})$ on path.
\end{definition}

Thus, the $(\sigma^{\mathcal{P}},\pi^{\mathcal{P}})$ assessment is the game-theoretic object induced by the generic protocol $\mathcal{P}$: it specifies the loyal actions prescribed by $\mathcal{P}$, a sequentially rational completion for faulty types, and the beliefs generated on path.

\begin{definition}[Protocol realization]
\label{def:protocol-outcome}
Let $\mathcal{F}:\mathcal{Z}\to\{0,1\}$ be a Boolean functionality. The protocol-encoded assessment $(\sigma^{\mathcal{P}},\pi^{\mathcal{P}})$ \emph{realizes} $\mathcal{F}$ if, for every on-path information set $I_i^{(r)}$ and every $x^{(r)}\in I_i^{(r)}$ with
$\pi_i^{\mathcal{P}}(x^{(r)}\mid I_i^{(r)})>0$,
\begin{equation}
\label{eq:protocol-realizes-outcome}
\mathbb{P}_{\sigma^{\mathcal{P}}}
\bigl(\mathcal{F}(Z)=1\mid x^{(r)}\bigr)=1,
\end{equation}
where $Z$ is the terminal node reached from $x^{(r)}$. When
$\mathcal{F}=\mathbf{IC1}\wedge\mathbf{IC2}$, we say that $\mathcal{P}$
\emph{achieves agreement} in $G^{(n,m)}$.
\end{definition}

Equation~\eqref{eq:protocol-realizes-outcome} says that the desired terminal property holds almost surely from every on-path node the player considers possible, including under mixed faulty behavior.
Realization, however, is relative to the prior and the selected faulty completion. Classical Byzantine correctness requires $\mathbf{IC1}\wedge\mathbf{IC2}$ for every admissible type profile and faulty behavior, which $\OM(m)$ guarantees when $n>3m$. Extensions to other functionalities and communication tasks are left to future work, as discussed in Section~\ref{sec:discussion}.

\begin{theorem}[Agreement-achieving protocols are on-path PBNE]
\label{thm:agreement-onpath-pbne}
Fix $G^{(n,m)}$ with $n,m\in\mathbb{N}$. If a deterministic protocol $\mathcal{P}$ achieves agreement in $G^{(n,m)}$, then its protocol-encoded assessment $(\sigma^{\mathcal{P}},\pi^{\mathcal{P}})$ is an on-path PBNE of $G^{(n,m)}$.
\end{theorem}

\begin{proof}
Fix a loyal player $G_i$ and an on-path information set $I_i^{(r)}$.
Let $\widehat{\tau}_i^{\,\mathcal{P}}$ be the continuation of $\sigma_i^{\mathcal{P}}$ from $I_i^{(r)}$, as before. Since $\mathcal{P}$ achieves agreement, Definition~\ref{def:protocol-outcome} implies that, from every node assigned positive on-path belief, following $\widehat{\tau}_i^{\,\mathcal{P}}$ against $\sigma_{-i}^{\mathcal{P}}$ reaches $\mathbf{IC1}\wedge\mathbf{IC2}$ with probability one. Assumption~\ref{ass:payoff} therefore gives the maximal loyal payoff at each such node, while any alternative continuation gives at most that payoff.

Averaging this node-wise inequality over $\pi_i^{\mathcal{P}}(\cdot\mid I_i^{(r)})$ shows that the prescribed continuation attains $V_i^{(r)}(I_i^{(r)})$, evaluated under $(\sigma^{\mathcal{P}},\pi^{\mathcal{P}})$.
As in Theorem~\ref{thm:onpath-sr-om}, the prescribed action therefore maximizes $Q_i^{(r)}$.
Thus, all loyal types are sequentially rational. Lemma~\ref{lem:faulty-completion} supplies sequential rationality for faulty types, and Lemma~\ref{lem:belief-update} gives Bayesian consistency on path. Hence $(\sigma^{\mathcal{P}},\pi^{\mathcal{P}})$ is an on-path PBNE.
\end{proof}

\section{Sequential Equilibrium and Protocol Recovery}
\label{sec:sequential-equilibrium}

The on-path PBNE results of Corollary~\ref{cor:om-onpath-pbne} and Theorem~\ref{thm:agreement-onpath-pbne} remain incomplete in one respect. At off-path information sets the Bayesian update of Lemma~\ref{lem:belief-update} is silent, so both the beliefs and the prescribed continuations are left free. A full PBNE requires these continuations to be sequentially rational, but does not determine the off-path beliefs. The standard game-theoretic remedy is requiring the candidate PBNE to additionally satisfy sequential equilibrium \citep{KrepsWilson1982}, i.e. off-path beliefs arise as limits of Bayesian beliefs under vanishing full-support perturbations.

In the Byzantine setting, this refinement also carries an operational reading. An off-path information set corresponds to a private view having zero probability under the candidate assessment, e.g., after a loyal malfunction, and a sequentially rational continuation tells a loyal player how to act after such an observation. This section interprets rational off-path completions as \emph{protocol recoveries}, specifying the best loyal behaviour after the protocol was broken. We then specialize to $\mathcal{P}=\mathrm{OM}(m)$, constructing the \emph{natural recovery} $(\widetilde{\sigma}^{\mathrm{OM}},\widetilde{\pi}^{\mathrm{OM}})$, and proving that it is sequentially rational at every information set and consistent in the sense of Kreps and Wilson.

\subsection{Consistent recoveries}
\label{subsec:seq-eq}
\label{subsec:recoveries}
\label{subsec:consistent-recoveries}

We begin by introducing the refinement of PBNE used to define consistent protocol recoveries and their operational interpretation.
Throughout this section, Nature's prior $\rho$ remains fixed, and the equilibrium concepts are applied to the prior-supported restriction of $G^{(n,m)}$.

\begin{definition}[Fully mixed strategy profile]
\label{def:fully-mixed}
A strategy profile $\sigma$ in $G^{(n,m)}$ is \emph{fully mixed} if $\sigma_i(a\mid I_i^{(r)})>0$ for every player $i$, every round $0\leq r<R(m)$, every information set $I_i^{(r)}$, and every feasible action $a\in A_i^{(r)}(I_i^{(r)})$.
\end{definition}

\begin{definition}[Sequential equilibrium]
\label{def:seq-eq}
An assessment $(\sigma,\pi)$ is a \emph{sequential equilibrium} of $G^{(n,m)}$ if it satisfies the following two conditions.
\begin{enumerate}
    \item \emph{Sequential rationality.} Condition~1 of Definition~\ref{def:pbne} holds at every information set.
    \item \emph{Consistency.} There exists a sequence $(\sigma^p,\pi^p)_{p\in\mathbb{N}}$ such that each $\sigma^p$ is fully mixed, each $\pi^p$ is obtained from $\sigma^p$ and $\rho$ by Bayes' rule (Lemma \ref{lem:belief-update}) at every information set, and $(\sigma^p,\pi^p)\to(\sigma,\pi)$ pointwise as $p\to\infty$.
\end{enumerate}
\end{definition}

Sequential equilibrium strengthens PBNE by requiring off-path beliefs to be limits of Bayes-updated beliefs under fully mixed perturbations.
A protocol, however, prescribes actions and beliefs only on path.
We therefore seek to extend the assessment $(\sigma^{\mathcal{P}},\pi^{\mathcal{P}})$ of a protocol $\mathcal{P}$ to every information set, leaving it unchanged on path, so that the result is a PBNE. Such an extension is a \textit{protocol} \emph{recovery}, and a recovery that is moreover a sequential equilibrium is a \emph{consistent recovery}.

\begin{definition}[(Consistent) protocol recovery]
\label{def:recovery}
Let $\mathcal{P}$ be a deterministic protocol with at most $R(m)-1$ communication rounds, and let
$(\sigma^{\mathcal{P}},\pi^{\mathcal{P}})$ be its protocol-encoded assessment. A
\emph{protocol recovery} for $\mathcal{P}$ is an off-path completion
$(\widetilde{\sigma}^{\mathcal{P}},\widetilde{\pi}^{\mathcal{P}})$ of this assessment, defined at every information set
of $G^{(n,m)}$, such that:
\begin{enumerate}
    \item $(\widetilde{\sigma}^{\mathcal{P}},\widetilde{\pi}^{\mathcal{P}})$ agrees with
    $(\sigma^{\mathcal{P}},\pi^{\mathcal{P}})$ at all on-path information sets;
    \item $(\widetilde{\sigma}^{\mathcal{P}},\widetilde{\pi}^{\mathcal{P}})$ is a PBNE of $G^{(n,m)}$.
\end{enumerate}
We refer to  $\widetilde{\sigma}^{\mathcal{P}}$ as the \emph{recovery policy} and to $\widetilde{\pi}^{\mathcal{P}}$ as the \emph{recovery diagnosis}.

If, in addition, $(\widetilde{\sigma}^{\mathcal{P}},\widetilde{\pi}^{\mathcal{P}})$ is a sequential equilibrium, i.e. the pointwise limit of fully mixed, Bayes-updated assessments, it is called a \emph{consistent recovery}.

\end{definition}

In words, recoveries are admissible off-path completions of the
protocol-encoded assessment. The terminology emphasizes the operational interpretation:
after observing an ``impossible'' transcript, a loyal player forms a diagnosis, namely a belief
over the compatible states, and then follows a recovery policy, namely a sequentially rational
continuation under that belief. Consistency further requires the diagnosis to be justified as
the limit of Bayesian beliefs under vanishing trembles, as the following section will make explicit.

\subsection{Constructing a natural recovery for $\mathrm{OM}$}
\label{subsec:natural-recovery}

We now fix $\mathcal{P}=\mathrm{OM}(m)$, with $n>3m$, and construct a \textit{natural recovery} $(\widetilde{\sigma}^{\mathrm{OM}},\widetilde{\pi}^{\mathrm{OM}})$.
Its
diagnosis $\widetilde{\pi}^{\mathrm{OM}}$ interprets an off-path observation by prioritizing the compatible histories that depart least from the prescribed behavior, while the natural policy $\widetilde{\sigma}^{\mathrm{OM}}$ specifies the continuation under that diagnosis. Loyal and faulty deviations are treated asymmetrically: loyal deviations are regarded as malfunctions, whereas faulty deviations are anticipated by the Byzantine threat model. Accordingly, whenever an observation admits an explanation without a loyal malfunction, the diagnosis assigns probability only to such nodes.

In the following, $\sigma_i^{\mathrm{OM}}(I)$ denotes the OM prescription at every information set reachable when loyal players follow the protocol, with arbitrary feasible actions chosen elsewhere.

\begin{definition}[Loyal-compliant nodes]
\label{def:compliant-nodes}
For $x\in\mathcal{X}^{(r)}$ and $0\leq s<r$, let $a_j^{(s)}(x)$ and $I_j^{(s)}(x)$ denote the realized action and information set of $G_j$ along the path to node $x$. The node is \emph{loyal-compliant} if, for every such round $s$ and every player \(G_j\) with \(t_j(x)=L\),
\[
    a_j^{(s)}(x)
    =
    \sigma^{\mathrm{OM}}_j\bigl(I_j^{(s)}(x)\bigr).
\]
We write \(\mathcal{C}\) for the set of loyal-compliant nodes. For an information set \(I\), define
\begin{equation}
\label{eq:nat-good}
     I_+:=\{x\in I:\rho(\mathbf t(x))>0\},
    \qquad
    \mathcal G(I):=I_+\cap\mathcal C.
\end{equation}
An information set is called \emph{good} if $\mathcal G(I)\ne\varnothing$ and \emph{bad} otherwise.
\end{definition}

Thus, \(\mathcal{G}(I)\) contains the prior-supported explanations of the player's observation under which no loyal player has departed from the protocol. A good information set admits at least one such explanation, whereas at a bad information set every prior-supported history involves loyal malfunctions.

The natural recovery will favor the compliant explanations, since loyal malfunctions are taken to be much rarer than faulty deviations. Whenever such explanations exist, including off-path ones, the diagnosis $\tilde\pi^{\OM}$ assigns all probability to them, and the policy $\tilde\sigma^{\OM}$ prescribes that loyal players continue following $\OM$.\footnote{Although Definition \ref{def:om-assessment} fixes loyal actions only on path, the OM prescription $\sigma^{\OM}(I)$ remains well defined (Definition \ref{def:OM}) at good off-path information sets, since all loyal players followed the protocol.}
Indeed, from these histories $\OM$ still guarantees agreement and hence the maximal loyal payoff.

\begin{definition}[Natural recovery]
\label{def:nat-recovery}
A protocol recovery
$(\tilde\sigma^{\OM},\tilde\pi^{\OM})$ of an $\OM$-induced assessment is \emph{natural} if, for every $I\in\mathcal I_i^{(r)}$ with $\mathcal G(I)\neq\varnothing$ and $\forall\,i\in N$, its diagnosis satisfies
\begin{equation}
\label{eq:nat-support}
 \supp\tilde\pi_I^{\OM}\subseteq\mathcal G(I),
\end{equation}
and, whenever $t_i(I)=L$,
its policy satisfies
\begin{equation}
\label{eq:nat-policy}
 \tilde\sigma_i^{\OM}(\cdot\mid I)
 =\delta_{\sigma_i^{\OM}(I)}.
\end{equation}
Here $\delta_a$ is the distribution concentrated on action $a$.
\end{definition}

To qualify as a protocol recovery, the natural assessment $(\tilde\sigma^{\OM},\tilde\pi^{\OM})$  we want to construct must coincide with $(\sigma^{\OM},\pi^{\OM})$ on path, and must be sequentially rational at every information set. In particular, all the prescriptions left unspecified by Definition~\ref{def:nat-recovery} must be best-response continuations. The following theorem establishes that such a construction is feasible within $G^{(n,m)}$, proving also consistency.

\begin{theorem}[Existence of a consistent natural recovery]
\label{thm:nat-existence}
Under Assumption~3.2, let $n>3m$. There exists an $\OM(m)$-induced assessment
of $G^{(n,m)}$ that admits a consistent natural recovery.
Equivalently, we can define an assessment $(\widetilde\sigma^{\mathrm{OM}},\widetilde\pi^{\mathrm{OM}})$ satisfying Eqs.\,\eqref{eq:nat-support}-\eqref{eq:nat-policy} that is a sequential equilibrium of $G^{(n,m)}$ and agrees on path with an $\OM$-induced assessment.
\end{theorem}

Sequential rationality of $(\widetilde\sigma^{\mathrm{OM}},\widetilde\pi^{\mathrm{OM}})$ at good loyal information sets follows from
Eqs.~\eqref{eq:nat-support}--\eqref{eq:nat-policy}, which ensure that the
prescribed $\OM$ continuation attains the loyal payoff ceiling.
At the remaining information sets, optimal continuations are obtained through a Nash equilibrium construction in a finite auxiliary game (see \ref{app:nat-optimality}).

In order to prove consistency, the proof constructs a converging sequence $(\sigma^\varepsilon,\pi^\varepsilon)$ of fully-mixed assessments, whose limit is $(\widetilde{\sigma}^{\mathrm{OM}},\widetilde{\pi}^{\mathrm{OM}})$.
To achieve that, it is sufficient to introduce small perturbations in the $\mathrm{OM}$ assessment, allowing alternative actions to be chosen probabilistically. In this way, every prior-supported information set becomes reachable and Bayes' rule can fix the beliefs $\pi^\varepsilon$ in every node of the tree. Loyal perturbations are made much rarer than faulty ones, so compliant explanations receive priority in the limit.
The full construction is given in ~\ref{app:nat-proof}.

The same recovery procedure can be applied to any  deterministic protocol $\mathcal{P}$ that
guarantees agreement and validity for every prior-supported type profile and every
faulty behavior (see ~\ref{app:nat-general}). With protocol recoveries established, Section~\ref{sec:agreement-encoding} introduces a Pareto refinement of on-path PBNE in order to establish the paper's main result: an exact characterization of agreement-achieving protocol encodings.

\section{Agreement as a Nash--Pareto Equilibrium}
\label{sec:agreement-encoding}

The results of Sections~\ref{sec:on-path-pbne} and \ref{sec:sequential-equilibrium} can be summarized as a one-way implication: every deterministic protocol that achieves agreement against every faulty behavior gives rise to a sequential equilibrium of the refined Byzantine game $G^{(n,m)}$. The converse is false.
PBNE alone can admit assessments whose prescribed actions lead to an outcome that violates agreement, while preserving sequential rationality, i.e. no loyal player can obtain a higher payoff by deviating.
For example, consider a type profile with a loyal commander and at least two loyal lieutenants. Suppose the commander orders \(0\), but the assessment prescribes every loyal lieutenant to decide \(1\), regardless of the message history. This satisfies \(\mathbf{IC1}\) but violates \(\mathbf{IC2}\). If one loyal lieutenant alone switches to \(0\) while another continues to decide \(1\), the resulting outcome also violates \(\mathbf{IC1}\), so the deviating lieutenant's payoff need not improve. Consequently, deciding \(1\) may remain a best response for every loyal lieutenant despite the failure of agreement.
The PBNE concept thus over-counts: it admits assessments that do not encode any agreement protocol.

To exclude these spurious equilibria, this section supplements PBNE with Pareto efficiency in loyal-conditioned welfare. The resulting Nash--Pareto refinement restores the converse implication and completes the correspondence between deterministic agreement-achieving protocols and their Nash--Pareto equilibrium encodings, as formalized in Theorem~\ref{thm:main-equivalence}.

\subsection{Loyal-conditioned welfare and Pareto efficiency}
\label{subsec:loyal-welfare}

PBNE is a local criterion: it rules out profitable unilateral deviations but does not exclude outcomes that admit a coordinated welfare improvement.
Under Assumption~\ref{ass:payoff}, a failure of agreement leaves loyal players strictly below their payoff ceilings and is therefore incompatible with global optimality.
To add this global comparison to our PBNE, we first define each player's welfare conditional on being loyal, then use these welfare values to define Pareto efficiency.\footnote{Unconditional Pareto comparisons can be uninformative because gains for loyal types may reduce faulty utilities, see \ref{app:refinement-comparison}. We therefore introduce a loyalty-conditioned adaptation of \textit{interim} welfare, averaging over the commander's order. For general \textit{ex-ante}, \textit{interim} and \textit{ex-post} comparisons, see \citet{HolmstromMyerson1983}; for \textit{interim} comparisons in communication games, see \citet[Section~6]{HellerKuzmics2024}.}
Such condition will sufficiently select only the agreement-realizing encodings from the entire on-path PBNE class.

\begin{definition}[Loyal-conditioned welfare]
\label{def:loyal-welfare}
For an assessment $(\sigma,\pi)$ of $G^{(n,m)}$ and a player $G_i$ with $\rho(t_i=L)>0$, the \emph{loyal-conditioned welfare} of $G_i$ is
\begin{equation}
\label{eq:loyal-welfare}
    \mathcal{W}_i(\sigma,\pi)
    \coloneqq
    \mathbb{E}_{\rho,\sigma}
    \bigl[u_i(Z)\mid t_i=L\bigr],
\end{equation}
where $Z$ is a terminal node induced by the prior type distribution $\rho$ and strategy profile $\sigma$.
\end{definition}

Conditioning on $t_i=L$ focuses the comparison on agreement and excludes the arbitrary payoffs permitted by Assumption~\ref{ass:payoff}. Although welfare is indexed by the full assessment $(\sigma,\pi)$, its outcome distribution depends only on $\rho$ and $\sigma$; the belief system $\pi$ instead enters the equilibrium requirements.

The welfare vector $(\mathcal{W}_i)_{i\in N}$ allows us to compare assessments globally and define Pareto efficiency. In particular, it detects coordinated improvements that cannot be achieved through a profitable unilateral deviation.

\begin{definition}[Pareto efficiency in loyal welfare]
\label{def:pareto}
An assessment $(\sigma,\pi)$ \emph{Pareto-dominates} another assessment $(\sigma',\pi')$ if
\begin{equation}
    \mathcal{W}_i(\sigma,\pi)
    \geq
    \mathcal{W}_i(\sigma',\pi')
    \qquad\text{for every }i\in N \text{ with }\rho(t_i=L)>0,
\end{equation}
with strict inequality for at least one such player. An assessment is \emph{Pareto-efficient} if it is not Pareto-dominated by any other assessment of the same game.
\end{definition}

To select agreement-realizing encodings, we combine this welfare comparison with the local optimality required by PBNE.

\begin{definition}[Nash--Pareto equilibrium]
\label{def:nash-pareto}
An assessment $(\sigma,\pi)$ of $G^{(n,m)}$ is a \emph{Nash–Pareto equilibrium} if it is both an on-path PBNE and Pareto-efficient in loyal-conditioned welfare, in the sense of Definition~\ref{def:pareto}.
\end{definition}

The two components of the Nash--Pareto criterion serve complementary purposes: on-path PBNE rules out profitable unilateral deviations, while loyal-conditioned Pareto efficiency selects outcomes aligned with the shared agreement objective of the loyal players.
The next subsection establishes that this refinement is equivalent to reaching agreement for deterministic protocol encodings.

\subsection{Nash--Pareto characterization of agreement}
\label{subsec:main-theorem}
We start by showing that the OM assessment is a Nash--Pareto equilibrium of $G^{(n,m)}$, then extend the result to every deterministic agreement-achieving protocol and prove the converse.
Corollary~\ref{cor:om-onpath-pbne} already established the on-path PBNE property; the following lemma supplies the welfare benchmark by showing that OM maximizes every defined loyal-welfare coordinate.

\begin{lemma}[Nash--Pareto optimality of OM]
\label{lem:pareto-om}
Fix $n,m\in\mathbb{N}$ with $n>3m$. For every player $G_i$ with $\rho(t_i=L)>0$ and every assessment $(\sigma,\pi)$ of $G^{(n,m)}$,
\begin{equation}
\label{eq:welfare-bound-om}
    \mathcal{W}_i
    \bigl(\sigma^{\mathrm{OM}},\pi^{\mathrm{OM}}\bigr)
    =
    \mathbb{E}_{\rho}
    \bigl[U_i^{\max}(\mathbf{t})\mid t_i=L\bigr]
    \geq
    \mathcal{W}_i(\sigma,\pi).
\end{equation}
Consequently, $(\sigma^{\mathrm{OM}},\pi^{\mathrm{OM}})$ is Pareto-efficient and hence a Nash--Pareto equilibrium.
\end{lemma}

\begin{proof}
By Theorem~\ref{thm:OM-correct}, every terminal node reached with positive probability under $\sigma^{\mathrm{OM}}$ satisfies agreement. Assumption~\ref{ass:payoff} therefore gives
\[
    \mathbb{E}_{\sigma^{\mathrm{OM}}}
    \bigl[u_i(Z)\mid\mathbf{t}\bigr]
    =U_i^{\max}(\mathbf{t})
\]
for every prior-supported profile $\mathbf{t}$ with $t_i=L$, including possibly mixed faulty completions. Taking the conditional expectation over $\rho$ yields the equality in \eqref{eq:welfare-bound-om}. Under any other assessment $(\sigma,\pi)$, the pointwise terminal bound
\[
    u_i(z)\leq U_i^{\max}(\mathbf{t})
\]
implies the corresponding inequality. Thus, no assessment can Pareto-dominate the $\mathrm{OM}$ assessment. Since $(\sigma^{\mathrm{OM}},\pi^{\mathrm{OM}})$ is also an on-path PBNE by Corollary~\ref{cor:om-onpath-pbne}, it is a Nash--Pareto equilibrium of $G^{(n,m)}$.
\end{proof}

The above payoff-ceiling argument generalizes to every globally optimal protocol, fixing Pareto-efficient encodings within the on-path PBNE class.

\begin{remark}[Pareto efficiency and PBNE]
    Within the protocol-encoded class, Pareto efficiency implies on-path PBNE when $n>3m$. By Lemma~\ref{lem:pareto-om}, a Pareto-efficient assessment must attain every defined loyal-welfare bound, since otherwise OM would dominate it. At any reached loyal information set, a positive conditional probability of a payoff below the ceiling would reduce that player's loyal welfare below its bound. The prescribed continuation therefore attains the conditional ceiling, and no unilateral continuation can improve it. Definition~\ref{def:protocol-encoding} supplies Bayesian beliefs on path and optimal continuations for faulty types, completing the on-path PBNE conditions. This implication need not hold for arbitrary assessments, whose faulty prescriptions may fail sequential rationality even when loyal welfare is maximized.
\end{remark}

The following theorem establishes that agreement-achieving protocols, and only such protocols, have Nash--Pareto encodings.
Agreement implies that the protocol encoding maximizes every player's loyal-conditioned welfare; conversely, any failure of agreement creates a welfare loss relative to the $\mathrm{OM}$ benchmark. These two directions complete the correspondence between agreement-achieving protocols and their Nash--Pareto equilibrium encodings, summarized in Figure~\ref{fig:contribution}.

\begin{theorem}[Nash--Pareto characterization of agreement]
\label{thm:main-equivalence}
Fix $n,m\in\mathbb{N}$ with $n>3m$, and consider $G^{(n,m)}$ under Assumption~\ref{ass:payoff}. Let $\mathcal{P}$ be a deterministic protocol encoded by the assessment $(\sigma^{\mathcal{P}},\pi^{\mathcal{P}})$.
The following are equivalent:
\begin{enumerate}
    \item $\mathcal{P}$ realizes $\mathcal{F}=\mathbf{IC1}\wedge\mathbf{IC2}$ in the sense of Definition~\ref{def:protocol-outcome}.

    \item $(\sigma^{\mathcal{P}},\pi^{\mathcal{P}})$ is a Nash--Pareto equilibrium of $G^{(n,m)}$.
\end{enumerate}
\end{theorem}

\begin{proof}
$(1)\Rightarrow(2)$. By Theorem~\ref{thm:agreement-onpath-pbne}, the protocol-encoding assessment is an on-path PBNE.
Moreover, by Assumption~\ref{ass:payoff}, agreement assigns every loyal player their maximal payoff at every terminal node with type profile $\mathbf{t}$ reached with positive probability.
Hence, for every $i$ with $\rho(t_i=L)>0$,
\begin{equation}
\label{eq:welfare-P-max}
    \mathcal{W}_i
    \bigl(\sigma^{\mathcal{P}},\pi^{\mathcal{P}}\bigr)
    =
    \mathbb{E}_{\rho}
    \bigl[U_i^{\max}(\mathbf{t})\mid t_i=L\bigr].
\end{equation}
This is the largest welfare that player $G_i$ can attain, so no assessment can Pareto-dominate $(\sigma^{\mathcal{P}},\pi^{\mathcal{P}})$. The encoding is thus Pareto-efficient and hence a Nash--Pareto equilibrium.

$(2)\Rightarrow(1)$. We prove the contraposition. Suppose that $\mathcal{P}$ does not achieve agreement in the sense of Definition \ref{def:protocol-outcome}.
Since the game is finite, there then exists a terminal node $z^\star$ with positive probability under $(\rho,\sigma^{\mathcal{P}})$ at which $\mathbf{IC1}\wedge\mathbf{IC2}$ fails. Its type profile $\mathbf{t}^\star$ has at least one loyal player $G_j$, because $n>m$.
Thus, $\rho(t_j=L)>0$, and Assumption~\ref{ass:payoff} gives
\[
u_j(z^\star)<U_j^{\max}(\mathbf{t}^\star)
\]
All other terminal payoffs are bounded by their corresponding ceilings, so
\[
    \mathcal{W}_j
    \bigl(\sigma^{\mathcal{P}},\pi^{\mathcal{P}}\bigr)
    <
    \mathcal{W}_j
    \bigl(\sigma^{\mathrm{OM}},\pi^{\mathrm{OM}}\bigr).
\]
For every other player $G_k$, Lemma~\ref{lem:pareto-om} gives the corresponding weak inequality. Thus, the $\mathrm{OM}$ assessment Pareto-dominates $(\sigma^{\mathcal{P}},\pi^{\mathcal{P}})$, contradicting the Pareto efficiency required by $(2)$.
\end{proof}

\begin{corollary}[Classical correctness under full support]
\label{cor:full-support}
Under the assumptions of Theorem~\ref{thm:main-equivalence}, suppose that $\rho(\mathbf{t})>0$ for every $\mathbf{t}\in\mathcal{T}_m$ and that the faulty-strategy completion assigns positive probability to every feasible action at every faulty information set. Then $\mathcal{P}$ satisfies $\mathbf{IC1}\wedge\mathbf{IC2}$ for every admissible type profile and every faulty behavior if and only if $(\sigma^{\mathcal{P}},\pi^{\mathcal{P}})$ is a Nash--Pareto equilibrium of $G^{(n,m)}$.
\end{corollary}

\begin{proof}
Under these assumptions, every execution in which the loyal players follow $\mathcal{P}$ has positive probability under $(\rho,\sigma^{\mathcal{P}})$. Hence some execution violates $\mathbf{IC1}\wedge\mathbf{IC2}$ if and only if $\mathcal{P}$ does not achieve agreement in the sense of Definition~\ref{def:protocol-outcome}, and Theorem~\ref{thm:main-equivalence} gives the claim.
\end{proof}

Such a completion exists, for instance, when faulty-type utilities are constant, as in Section~\ref{subsec:worked-example}.

The above on-path equivalence is preserved by consistent recoveries, which leave the encoded terminal distribution unchanged.

\begin{corollary}[Recovery extension]
\label{cor:agreement-sequential-extension}
Under the assumptions of Theorem~\ref{thm:main-equivalence}, let
$(\widetilde\sigma^{\mathcal P},\widetilde\pi^{\mathcal P})$
be a consistent recovery of a protocol encoding
$(\sigma^{\mathcal P},\pi^{\mathcal P})$.
The recovery is Pareto-efficient in loyal welfare if and only if
$\mathcal P$ achieves agreement in the sense of
Definition~\ref{def:protocol-outcome}.
\end{corollary}

\begin{proof}
By Definition~\ref{def:recovery}, the two assessments agree at every
information set reached under the encoding. Induction over rounds
therefore gives the same terminal distribution and hence
\[
\mathcal W_i
(\widetilde\sigma^{\mathcal P},\widetilde\pi^{\mathcal P})
=
\mathcal W_i
(\sigma^{\mathcal P},\pi^{\mathcal P})
\]
for every $i$ with $\rho(t_i=L)>0$.
By Lemma~\ref{lem:pareto-om}, this common welfare vector is
Pareto-efficient exactly when every defined loyal-welfare bound
is attained. The payoff-ceiling argument in the proof of
Theorem~\ref{thm:main-equivalence} makes this equivalent to
realization of agreement.
\end{proof}

Importantly, the
characterization in Theorem~\ref{thm:main-equivalence} is restricted to protocol-encoding assessments: it identifies exactly when the encoding of a deterministic protocol is a Nash--Pareto equilibrium, but does not assert that every Nash--Pareto equilibrium of $G^{(n,m)}$ encodes such a protocol; mixed equilibria, in particular, fall outside its scope.
Theorem \ref{thm:main-equivalence} turns equilibrium selection into a method of protocol design: an agreement-realizing encoding determines the local prescriptions to be implemented, and its welfare identifies the collective objective attained by those prescriptions.

Section~\ref{subsec:mixed-equilibria} extends this result to public, type-independent mixtures, while Section~\ref{subsec:approximate-agreement} quantifies the relation between loyal-welfare loss and the probability of agreement failure.
Finally, Section~\ref{subsec:worked-example} uses the Nash-Pareto characterization to search for communication-minimal protocols that achieve agreement.

\subsection{Public mixtures of deterministic protocols}
\label{subsec:mixed-equilibria}

We consider an \textit{ex-ante} public lottery over deterministic protocols. Before Nature draws the %
type profile from common prior $\rho$, an external randomization device selects a protocol $\mathcal{P}_k$ with probability $\lambda_k$ and publicly announces the selection. Conditional on this announcement, the players execute the selected deterministic protocol.

\begin{proposition}[Public mixtures of agreement protocols]
\label{prop:mixed-pareto}
Fix $n,m\in\mathbb{N}$ with $n>3m$, and consider $G^{(n,m)}$ under Assumption~\ref{ass:payoff}. Let
\[
    \overline{\mathcal{P}}
    =
    \sum_{k=1}^{K}\lambda_k\mathcal{P}_k,
    \qquad
    \lambda_k\geq 0,
    \qquad
    \sum_{k=1}^{K}\lambda_k=1,
\]
denote a public, type-independent lottery over deterministic protocols. Its protocol-encoding assessment is a Nash--Pareto equilibrium if and only if every protocol $\mathcal{P}_k$ with $\lambda_k>0$ achieves agreement.

Consequently, within this class of public mixtures, the Nash--Pareto set is the convex hull of the deterministic Nash--Pareto protocol encodings.
\end{proposition}

\begin{proof}[Proof]
If every $\mathcal{P}_k$ in the support achieves agreement, then Theorem~\ref{thm:main-equivalence} implies that each corresponding encoding is a Nash--Pareto equilibrium. Conditional on the public lottery outcome, the selected protocol is therefore sequentially rational and gives every loyal player her maximal payoff. Averaging over the lottery preserves both properties.

Conversely, suppose that some $\mathcal{P}_k$ with $\lambda_k>0$ fails agreement. By Assumption~\ref{ass:payoff}, its execution produces a strict welfare loss for some loyal player on a positive-probability type profile. Because no other protocol can give that player more than her maximal payoff, the remaining components of the mixture cannot offset this loss. The mixture is therefore Pareto-dominated by the $\mathrm{OM}(m)$ assessment and cannot be a Nash--Pareto equilibrium.
\end{proof}

Thus, public randomization does not generate fundamentally new agreement outcomes: it only forms lotteries over deterministic agreement-achieving protocols. This conclusion is restricted to public, type-independent mixtures and does not characterize arbitrary mixed behavioral equilibria.

\subsection{Approximate agreement and welfare robustness}
\label{subsec:approximate-agreement}

The exact characterization of Theorem \ref{thm:main-equivalence} is binary: a protocol either achieves agreement on every prior-supported type profile or it does not. We now quantify the approximate case in which occasional failures might occur. The main idea is that a small probability of disagreement produces a small welfare loss; conversely, a small welfare loss limits the probability of disagreement, provided that every agreement failure incurs a non-zero payoff penalty.

\begin{definition}[$\varepsilon$-Pareto efficiency]
\label{def:eps-pareto}
For $\varepsilon\geq0$, an assessment $(\sigma,\pi)$ is \emph{$\varepsilon$-Pareto-efficient} if there is no assessment $(\sigma',\pi')$ such that
\[
    \mathcal{W}_i(\sigma',\pi')
    \geq
    \mathcal{W}_i(\sigma,\pi)
    \qquad\text{for every }i\text{ with }\rho(t_i=L)>0,
\]
and
\[
    \mathcal{W}_j(\sigma',\pi')
    >
    \mathcal{W}_j(\sigma,\pi)+\varepsilon
\]
for at least one such player $G_j$.
\end{definition}

This definition permits Pareto improvements of at most $\varepsilon$ in each welfare coordinate. It therefore measures the distance of an assessment from the loyal-welfare Pareto frontier.

\begin{definition}[$\varepsilon$-agreement]
\label{def:eps-agreement}
Fix a deterministic protocol $\mathcal{P}$ with encoding $(\sigma^{\mathcal P},\pi^{\mathcal P})$. Let $Z$ be a terminal node reached under $\rho$ and $\sigma^{\mathcal P}$, and define

\begin{equation}
\label{eq:agreement-failure-set}
 A_{\mathcal P}=\{Z\text{ violates }\mathbf{IC1}\wedge\mathbf{IC2}\}.
\end{equation}

The protocol achieves \emph{$\varepsilon$-agreement} if
\begin{equation}
    \mathbb P_{\rho,\sigma^{\mathcal P}}(A_{\mathcal P})\leq\varepsilon.
\end{equation}

i.e. agreement fails with probability $\leq \varepsilon$ under the prior $\rho$ and the encoded profile $\sigma^{\mathcal P}$.
\end{definition}

We can now make our intuition precise by bounding the agreement-failure probability in terms of the welfare loss, and conversely. For this purpose, assume $u_i\in[0,1]$ for loyal types and $U_i^{\max}\equiv1$. Since the game is finite, the strict payoff loss at agreement-violating terminals has a positive minimum:
\begin{equation}
\label{eq:agreement-payoff-gap}
    \Delta
    \coloneqq
    \min_{\substack{
        z\in\mathcal Z,\,i\in N:\\
        t_i(z)=L,\;
        z\text{ violates }
        \mathbf{IC1}\wedge\mathbf{IC2}
    }}
    \bigl(1-u_i(z)\bigr)
    >0.
\end{equation}
Under Assumption~\ref{ass:payoff}, the chosen normalization gives $\Delta=1$; retaining $\Delta$ also covers generic normalized payoffs that remain positive after failure but lie strictly below the ceiling.
Let
\[
    p_i\coloneqq\rho(t_i=L),
    \qquad
    p_{\min}\coloneqq\min_{i\in N:\,p_i>0}p_i.
\]

\begin{theorem}[Quantitative agreement--welfare bounds]
\label{thm:approximate-equivalence}
Fix $n,m\in\mathbb{N}$ with $n>3m$, and let $\mathcal{P}$ be a deterministic protocol with encoding $(\sigma^{\mathcal{P}},\pi^{\mathcal{P}})$.

\begin{enumerate}
    \item If $\mathcal{P}$ achieves $\varepsilon$-agreement, then its encoding is
    \[
        \frac{\varepsilon}{p_{\min}}
        \text{-Pareto-efficient}.
    \]

    \item If its encoding is $\delta$-Pareto-efficient, then
    \[
        \mathbb P_{\rho,\sigma^{\mathcal P}}(A_{\mathcal P})
        \leq
        \frac{\sum_{i\in N}p_i}
             {(n-m)\Delta}\,\delta.
    \]
\end{enumerate}
\end{theorem}

\begin{proof}[Proof]
For each player $G_i$ with $p_i>0$, define the welfare deficit relative to the $\mathrm{OM}$ assessment by
\[
    D_i(\mathcal{P})
    \coloneqq
    \mathcal{W}_i
    \bigl(\sigma^{\mathrm{OM}},\pi^{\mathrm{OM}}\bigr)
    -
    \mathcal{W}_i
    \bigl(\sigma^{\mathcal{P}},\pi^{\mathcal{P}}\bigr).
\]
Agreement gives payoff $1$, so any deficit is concentrated on $A_{\mathcal{P}}$. Therefore,
\[
    D_i(\mathcal{P})
    \leq
    \mathbb P_{\rho,\sigma^{\mathcal P}}(A_{\mathcal P}\mid t_i=L)
    \leq
    \frac{\mathbb P_{\rho,\sigma^{\mathcal P}}(A_{\mathcal P})}{p_i}.
\]
If $\mathbb P_{\rho,\sigma^{\mathcal P}}(A_{\mathcal P})\leq\varepsilon$, then
\[
    D_i(\mathcal{P})
    \leq
    \frac{\varepsilon}{p_{\min}}, \forall i\textrm{ with }p_i>0
\]
Since the $\mathrm{OM}(m)$ assessment maximizes every welfare coordinate, no assessment can improve one coordinate by more than this amount while weakly improving all the others. This proves the first implication.

For the converse, $\delta$-Pareto efficiency implies
\[
    D_i(\mathcal{P})\leq\delta, \forall i \textrm{ with }p_i>0
\]
Otherwise, the $\mathrm{OM}(m)$ assessment would provide a Pareto improvement larger than $\delta$. By the minimum payoff-gap definition in Eq.~\eqref{eq:agreement-payoff-gap},
\[
    D_i(\mathcal{P})
    \geq
    \Delta\cdot
    \mathbb P_{\rho,\sigma^{\mathcal P}}(A_{\mathcal P}\mid t_i=L),
\]
and hence
\[
    \mathbb P_{\rho,\sigma^{\mathcal P}}\bigl(A_{\mathcal P}\cap\{t_i=L\}\bigr)
    \leq
    \frac{p_i\delta}{\Delta}.
\]
For $p_i=0$, both sides of the last inequality are zero, so it holds for every $i\in N$.
Each failed execution is counted once for every loyal player,
hence at least $n-m$ times. Summing the preceding inequality
over all players therefore gives
\[
    (n-m)\cdot\mathbb P_{\rho,\sigma^{\mathcal P}}(A_{\mathcal P})
    \leq
    \sum_{i\in N}
    \mathbb P_{\rho,\sigma^{\mathcal P}}
    \bigl(A_{\mathcal P}\cap\{t_i=L\}\bigr)
    \leq
    \frac{\delta}{\Delta}\sum_{i\in N}p_i.
\]
Dividing by $n-m$ yields the claimed bound on the
agreement-failure probability for a $\delta$-Pareto-efficient
encoding.
\end{proof}

Thus, the theorem bounds agreement-failure probability and distance from the loyal-welfare Pareto frontier in terms of one another, with constants determined by loyalty conditioning and the minimum payoff loss under disagreement.

\subsection{Worked examples: from equilibrium search to protocol synthesis}
\label{subsec:worked-example}

We illustrate how the passage from a Nash--Pareto equilibrium to its
protocol read-off can yield new communication protocols. We consider two
instances with at most one faulty player, \(n=4,m=1\) and \(n=5,m=1\),
using the same search space so that they differ only in the number of
players. Since searching over all deterministic strategies of the
extensive-form game is prohibitively expensive even in these small
instances, we restrict attention to a tractable family based on the
two-round structure of \(\mathrm{OM}(1)\). Within this family, the search may
vary its two main ingredients: which lieutenants forward the commander's
order and how the resulting reports are combined into a final decision.
This restriction is specific to the worked examples and is not imposed on
the general framework.

The first communication round is fixed: the commander $G_0$ sends its order to
every lieutenant $G_1, \ldots ,G_{n-1}$. In the second round, only a subset
\[
    C\subseteq\{G_1,\ldots,G_{n-1}\}
\]
forwards the value received from the commander to every other lieutenant,
while each lieutenant outside \(C\) remains silent. Varying \(C\) allows us
to compare communication patterns with different numbers of transmitted
messages. We call $C$ the \emph{relay committee}.

Once \(C\) is fixed, each lieutenant \(G_i\) forms a
binary vector \(x_{i,C}\in\{0,1\}^{|C|}\) containing one value for each
member of \(C\), with silence replaced by \(0\). These vectors may differ
across lieutenants because a faulty relay may send different values to them.

The protocol must specify a decision for every possible report vector. We
represent this terminal prescription by a deterministic Boolean rule
\[
    d_C:\{0,1\}^{|C|}\longrightarrow\{0,1\},
\]
which every loyal lieutenant applies to its own vector $x_{i,C}$. Thus, the
pair \((C,d_C)\) specifies one candidate loyal protocol in the restricted
family: \(C\) determines who communicates, and \(d_C\) determines how the
received reports are converted into a decision.

For every pair \((C,d_C)\), let
\((\sigma^{C,d_C},\pi^{C,d_C})\) denote its protocol-encoded assessment.
We take faulty players to be indifferent among their actions, allowing a
full-support faulty-strategy completion, and obtain the on-path beliefs
\(\pi^{C,d_C}\) by Bayesian updating.

Let \(\rho\) be uniform on \(\mathcal{T}_1\), and give every loyal player the
indicator payoff
\[
    u_i(z)=\mathbf{1}\{\mathbf{IC1}\wedge\mathbf{IC2}\}.
\]
The welfare of a candidate can then in principle be computed by exhaustive evaluation.
For each loyal player \(G_i\), we enumerate the type profiles in which \(t_i=L\) and all message sequences available to the faulty player.
If \(a_F\) denotes such a sequence and \(z(C,d_C;t,a_F)\) the resulting terminal node, then
\[
\begin{split}
    \mathcal{W}_i(\sigma^{C,d_C},\pi^{C,d_C})
    ={}&
    \sum_{\substack{t\in\mathcal{T}_1\\ t_i=L}}
    \rho(t\mid t_i=L)
    \sum_{a_F}
    \sigma_F(a_F\mid t) \\
    &\times
    \mathbf{1}
    \bigl\{
        \mathbf{IC1}\wedge\mathbf{IC2}
        \text{ holds at }z(C,d_C;t,a_F)
    \bigr\}.
\end{split}
\]
The calculation is performed for both possible initial orders of the
commander. Because the faulty completion has full support, every admissible
faulty behavior has positive probability. Consequently,
\[
    \mathcal{W}_i(\sigma^{C,d_C},\pi^{C,d_C})=1
    \qquad\text{for every }G_i
\]
if and only if the candidate satisfies agreement and validity in every
admissible execution.

This also provides the Nash--Pareto test. A candidate attaining welfare
\(1\) for every player gives each loyal player her maximal payoff after
every on-path history and is therefore an on-path PBNE and Pareto-efficient.
If some welfare coordinate is below \(1\), the candidate is Pareto-dominated
by the \(\mathrm{OM}(1)\) assessment. Hence the Nash--Pareto encodings in
this family are precisely those attaining welfare \(1\) for every player.

Finding these encodings is a finite enumeration problem. For a committee of
size \(k\), there are \(\binom{n-1}{k}\) possible choices of \(C\). The rule
\(d_C\) has \(2^k\) possible binary inputs and may assign either output to
each of them, giving \(2^{2^k}\) possible rules. The total number of
candidate loyal prescriptions is therefore
\[
    N_n
    =
    \sum_{k=0}^{n-1}
    \binom{n-1}{k}2^{\,2^k}.
\]

\begin{example}[\(n=4,m=1\): recovering \(\mathrm{OM}(1)\)]
\label{ex:n4m1-equilibrium-search}

With three lieutenants, the number of candidate prescriptions is
\[
    N_4
    =
    2+3\cdot4+3\cdot16+256
    =
    318.
\]
Applying the welfare calculation above yields a single candidate attaining
welfare \(1\) for every player. Denoting its assessment by
\((\sigma^\star,\pi^\star)\), its committee and decision rule are
\[
    C^\star=\{G_1,G_2,G_3\},
    \qquad
    d_{C^\star}(x)
    =
    \begin{cases}
        1,& |x|\geq2,\\
        0,& |x|\leq1,
    \end{cases}
\]
where \(|x|\) is the Hamming weight of \(x\).

The uniqueness of \((C^\star,d_{C^\star})\) within the restricted
relay-committee family can be understood directly. If only two
lieutenants relay, the same vector \((0,1)\) can arise when the loyal
commander orders \(0\) and the second relay is faulty, or when it orders
\(1\) and the first relay is faulty. Validity would therefore require both
\[
    d_C(0,1)=0
    \qquad\text{and}\qquad
    d_C(0,1)=1,
\]
which is impossible. A single relay cannot succeed because its message may
be controlled entirely by the faulty player. Hence all three lieutenants
must relay.

With three relays, a loyal commander's order \(0\) produces a vector of
Hamming weight at most one, while an order \(1\) produces a vector of weight
at least two. Validity therefore fixes \(d_{C^\star}\) uniquely as the
majority rule.

We now read the protocol from the loyal component of \(\sigma^\star\).
The committee \(C^\star\) prescribes that every lieutenant forwards the
value received from the commander, while \(d_{C^\star}\) prescribes a
majority decision. Together with the fixed first round, this gives:
\begin{enumerate}
    \setlength\itemsep{1pt}
    \item the commander sends its order to every lieutenant;
    \item every lieutenant forwards the received value to the other two;
    \item every lieutenant decides the majority of the three values.
\end{enumerate}
These are precisely the instructions of \(\mathrm{OM}(1)\). Thus, the
unique Nash--Pareto loyal prescription in the restricted search space
recovers the classical protocol.
\end{example}

\begin{example}[\(n=5,m=1\): synthesizing a sparse protocol]
\label{ex:n5m1-equilibrium-search}

With four lieutenants, the number of candidate prescriptions is
\[
    N_5
    =
    2+4\cdot4+6\cdot16+4\cdot256+2^{16}
    =
    66\,674.
\]

Exhaustive evaluation identifies \(68\) Nash--Pareto loyal prescriptions.
Of these, \(64\) retain the four-relay communication pattern of
\(\mathrm{OM}(1)\) and differ only in how they resolve tied
inputs.\footnote{With four relays, a loyal commander ensures at least
three values equal its order, leaving the
\(\binom{4}{2}=6\) vectors containing two zeros and two ones unrestricted.
Such vectors can arise only when the commander is faulty. Since \(m=1\), all
lieutenants are loyal and obtain the same vector, so either output preserves
agreement. Assigning either output independently to the six vectors gives
\(2^6=64\) decision rules.}
The remaining \(\binom{4}{3}=4\) prescriptions use majority with three
relays, one for each choice of the lieutenant that remains silent. They
therefore define a new, sparser communication pattern, using
\(4+3\cdot3=13\) non-silent messages instead of the
\(4+4\cdot3=16\) messages used by the four-relay prescriptions. Since no
committee of at most two relays can guarantee validity, these four
prescriptions are the most communication-efficient equilibria in the considered
restricted search space. Breaking
this symmetry by player index, we select
\[
    C^\star=\{G_1,G_2,G_3\},
    \qquad
    d_{C^\star}=\operatorname{majority}.
\]
Let \((\sigma^\star,\pi^\star)\) be the corresponding Nash--Pareto
assessment with loyal prescriptions:
\begin{enumerate}
    \setlength\itemsep{1pt}
    \item \(G_0\) sends its order to all four lieutenants;
    \item \(G_1,G_2,G_3\) forward their received values to all other
    lieutenants, and \(G_4\) remains silent;
    \item every lieutenant decides the majority of the three values
    associated with \(G_1,G_2,G_3\).
\end{enumerate}

\begin{proof}[Correctness of the recovered protocol]
Suppose first that \(G_0\) is loyal, with order \(v\). At most one of the
three relays is faulty, so every loyal lieutenant obtains at least two
values equal to \(v\) and therefore decides \(v\). This establishes both
agreement and validity.
If \(G_0\) is faulty, all four lieutenants are loyal because \(m=1\). The
three relays therefore forward their values consistently, so every
lieutenant obtains the same three values and decides the same majority.
Agreement follows, while validity imposes no requirement when the commander
is faulty. Hence the protocol satisfies \(\mathbf{IC1}\) and
\(\mathbf{IC2}\).
\end{proof}

Thus, unlike the \(n=4\) search, which uniquely recovers
\(\mathrm{OM}(1)\), the \(n=5\) search produces several Nash--Pareto
encodings. Selecting a communication-minimal encoding and reading off its
loyal prescriptions yields the sparse three-relay protocol.
\end{example}

\section{Computational Scope and Protocol Synthesis}
\label{sec:computational}

The worked examples above show how Nash--Pareto protocol encodings can be
enumerated within a small, structured family. We now briefly examine why the
general synthesis problem is difficult, although developing efficient
algorithms lies beyond the scope of this work. We first ask how large the
game representation is and how costly it is to verify a proposed protocol.
We then review exact and approximate methods for finding such protocols.

\subsection{Representation and verification}
\label{subsec:computational-scope}

\paragraph{Representation}
The main dimensions of \(G^{(n,m)}\) are
\begin{equation}
\label{eq:game-sizes}
    |\mathcal{T}_m|
    =
    2\cdot\sum_{k=0}^{m}\binom{n}{k},
    \qquad
    R(m)=m+2,
    \qquad
    |A_i^{(r)}(I)|= 3^{\,|B_i^{(r)}|}\quad(0\leq r\leq m).
\end{equation}
For fixed \(m\), the type space is polynomial in \(n\) and the horizon is
constant. The message histories nevertheless cause a rapid state-space
expansion: after $r$ communication rounds,
\[
    |\mathcal{H}^{(r)}|
    =
    3^{\,\sum_{s=0}^{r-1}\sum_{i\in N}|B_i^{(s)}|}.
\]

Thus, the number of nodes through round \(R(m)\) is at most
\[
    2^n\cdot|\mathcal{T}_m|
    \sum_{r=0}^{m+1}|\mathcal{H}^{(r)}|
    =3^{\,O(n^{m+1})},
\]
where the last equality holds with the recursive
slot assignment of $\mathrm{OM}(m)$.

Therefore, once the game tree is explicit, checking a fixed assessment is polynomial in
its size. The difficulty is that the tree itself can grow exponentially with
the number of players \(n\) and rounds \(m\). Using its normal form only
increases this cost: each pure strategy must specify an action at every
information set, so the number of such plans can be doubly exponential.

\paragraph{Verification}
For a fixed protocol-encoded assessment
\((\sigma^{\mathcal{P}},\pi^{\mathcal{P}})\), verification requires two
checks. First, on-path sequential rationality is tested by evaluating
\(Q\)-values backward from the terminal histories and confirming that the
prescribed continuation attains \(V_i^{(r)}(I)\) at every reached information set $I$. Second, under \(n>3m\), Lemma~\ref{lem:pareto-om} reduces Pareto optimality to
\begin{equation}
\label{eq:computational-welfare-check}
    \mathcal{W}_i
    \bigl(\sigma^{\mathcal{P}},\pi^{\mathcal{P}}\bigr)
    =
    \mathbb{E}_{\rho}
    \bigl[U_i^{\max}(\mathbf{t})\mid t_i=L\bigr]
    \qquad\text{for every }G_i \text{ with }\rho(t_i=L)>0.
\end{equation}
For the indicator payoffs and full-support faulty completions used in our
examples, the latter is equivalent to checking
\(\mathbf{IC1}\wedge\mathbf{IC2}\) on every prior-supported execution.

Both checks are polynomial in the size of the explicit game tree; the
bottleneck is again constructing that tree. For sufficiently symmetric protocols, verification can avoid exploring every possible execution separately. Threshold automata treat processes that behave alike as a single group and track only how many processes are in each state. This approach, implemented in the Byzantine Model Checker~\citep{KonnovEtAl2023}, enables verification for some Byzantine- and crash-tolerant algorithms, although it does not apply to all
protocols.

\subsection{Template-restricted exact synthesis}
\label{subsec:exact-synthesis}

The verification procedure above determines whether a fixed protocol encoding
is Nash--Pareto, but it does not explain how to find one. Synthesis, the task of finding a protocol rather than checking a fixed one, must determine both the messages exchanged and the players' decision rules.
This makes it considerably harder than verification. Even modifying an existing distributed program to tolerate faults is NP-complete in the size of its state space \citep{BonakdarpourKulkarniAbujarad2012}. Although this does not establish the same complexity for \(G^{(n,m)}\), it suggests that unrestricted search is unlikely to be practical. A common workaround is to fix a simple protocol template and search only over the remaining choices.
This can make exact search feasible, but only within the chosen family of protocols and often only for small instances.

A particularly relevant example is the parameterized method of \citet{LazicEtAl2018}.
Their method fixes the protocol structure and searches only over unspecified quorum thresholds.
Quorum thresholds specify how many matching messages a process must receive before acting and are typically written as \(an+bt+c\), where \(n\) is the number of processes, \(t\) the fault bound, and \(a,b,c\) are synthesized.
The method then verifies the resulting thresholds for every admissible \(n\) and \(t\).
Applied to BOSCO, an asynchronous Byzantine consensus protocol that can decide after one communication step under favorable conditions~\citep{SongVanRenesse2008}, it recovered the protocol's thresholds in about \(24\) minutes on \(64\) cores, examining roughly \(425\) of \(2^{36}\) possible coefficient assignments. Adapting this method to our setting would require both restricting the protocol space to a threshold-based template and extending the verification step to encode beliefs, sequential optimality, and Pareto welfare. Determining whether these conditions admit a tractable symbolic representation is left for future work.

The epistemic approach of \citet{AlpturerEtAl2025} is closer to our goal, as it searches for optimal decision rules rather than merely verifying correctness. It fixes how agents exchange information and finds rules that let them decide as early as their information allows. The method handles basic agreement problems with up to five agents, while richer models time out with only three or four. Its notion of optimality, however, concerns decision time under a fixed communication policy, rather than the sequential rationality and Pareto welfare we seek; adapting the method to our framework would therefore require further work.

Other synthesis methods likewise make the search manageable by fixing part of
the protocol in advance. Some begin with an existing program and modify it to
tolerate faults
\citep{KulkarniAroraChippada2001,BonakdarpourKulkarniAbujarad2012}, while
\citet{EgolfTripakis2025} search within a user-specified protocol template. A
similar approach here could fix, for example, the number of rounds,
communication graph, and form of the decision rules, and search over the
remaining choices. Our characterization supplies the conditions for evaluating
the resulting candidates: belief-dependent sequential rationality and the
welfare condition in Eq.~\eqref{eq:computational-welfare-check}. Existing
synthesis frameworks do not encode these game-theoretic conditions directly
and would therefore need to be adapted to our setting. They nevertheless
provide promising starting points for automated protocol discovery.

\subsection{Approximate and learning-based search}
\label{subsec:approximate-synthesis}

Even after restricting the protocol space, exact search may be prohibitively
expensive. Sampling does not solve the search problem, but it can efficiently
evaluate a proposed candidate. Since each loyal player's indicator payoff lies in \([0,1]\),
Hoeffding's inequality and a union bound imply that
\[
    S \geq
    \frac{1}{2\eta^2}
    \log\!\left(\frac{2n}{\delta}\right)
\]
independent samples per player \(G_i\) with \(\rho(t_i=L)>0\) suffice to estimate all welfare coordinates within
\(\eta\) of a fixed candidate, with probability at least \(1-\delta\). Combined with the approximate
characterization of Section~\ref{sec:agreement-encoding}, this bounds the
prior-weighted probability of agreement failure. Thus, average welfare can be
evaluated with a sample cost that grows only logarithmically with the number of
players. Sampling cannot, however, rule out rare faulty executions or verify
sequential rationality, so it is useful for ranking candidates rather than
certifying the final protocol.

Candidate protocols can also be improved iteratively rather than enumerated.
Counterfactual regret minimization updates local decisions according to how much
better alternative actions would have performed
\citep{ZinkevichEtAl2007}, while policy-space response oracles repeatedly generate
approximate best responses and compare them in a smaller empirical game
\citep{LanctotEtAl2017}. These methods have strong guarantees mainly in
two-player zero-sum games, so in our multiplayer, general-sum setting they should
be regarded as heuristics. They could nevertheless search over structured
choices such as relay sets, threshold rules, decision trees, or learned local
policies using sampled type profiles and faulty behaviors.

Taken together, existing exact and approximate methods suggest a practical way
to implement our framework. One could restrict the protocol structure, generate
candidates through constraint solving or learning, test them against sampled
and adversarial executions, and formally verify the most promising candidates.
Our characterization supplies the welfare and sequential-rationality criteria
for this search, while off-path recovery can be added after an on-path protocol
encoding has been selected. These methods therefore do not provide a general
efficient synthesis algorithm, but they could make automated protocol discovery
within our framework computationally feasible.

\section{Conclusion and Future Directions}
\label{sec:discussion}

Reliable coordination is essential in distributed systems, including computer
networks, distributed databases, and multi-agent systems, but becomes difficult
when some participants may fail or act adversarially. The Byzantine Generals'
Problem provides an early formalization of this challenge. In the oral-message
model, agreement can be guaranteed against at most \(m\) faulty players precisely
when \(n>3m\), for $n\geq3$. For variants that remain close to this setting, new protocols can
often be obtained by adapting a known solution and verifying that the modified
protocol satisfies the desired correctness conditions. This approach is practical
when the two settings are sufficiently similar, so that only a manageable
neighborhood of the original protocol must be explored. It becomes less suitable,
however, when no closely related protocol is known or when the goal is to search
more broadly for efficient solutions.

In this work, we take a step towards a more systematic approach to protocol discovery. We represent a communication problem  as an extensive-form game that preserves its communication and information structure, with messages and decisions modeled as actions.
Crucially, utilities must be chosen so that the relevant players attain maximal welfare precisely when the protocol's correctness conditions are satisfied.
Then, protocols can be identified with strategy profiles of the resulting game characterized by the Nash--Pareto criterion:
on-path sequential rationality requires the prescribed actions to remain optimal throughout the realized communication process, while Pareto efficiency excludes profiles that leave some relevant player's attainable welfare unrealized.
Protocol discovery thus becomes a search over equilibrium strategy profiles, thus also allowing known solutions to be further optimized for round or message complexity.

We instantiate this framework for the traditional oral-message formulation of the
Byzantine Generals' Problem. The resulting game preserves the recursive structure
and information pattern of \(\mathrm{OM}(m)\). We establish its equilibrium
properties under the classical bound \(n>3m\) and prove the desired correspondence:
a deterministic protocol encoding achieves Byzantine agreement exactly when it
satisfies our Nash--Pareto criterion. We then extend this characterization to
publicly randomized and approximate protocols.

Through worked examples, we demonstrate how the Nash--Pareto characterization can
be used for protocol discovery within restricted families of deterministic
two-round protocols. For \(G^{(4,1)}\), the search recovers the standard \(\mathrm{OM}(1)\) protocol. For \(G^{(5,1)}\), it finds a valid protocol using three relays
instead of the four used by \(\mathrm{OM}(1)\), demonstrating that the
framework can also reduce communication.

Finding a Nash--Pareto protocol encoding in a large sequential game is
computationally demanding. Nevertheless, constraint-based synthesis, sampling,
and iterative game-solving methods could make restricted or approximate searches
feasible. These methods must be adapted to the information structure of
\(G^{(n,m)}\), the combined equilibrium and welfare conditions, and the need to
certify worst-case agreement. We leave this computational synthesis for the
Byzantine Generals' Problem to future work.

Another direction is to apply the framework to other communication and
consensus models. Natural examples include authenticated Byzantine agreement,
where threshold signatures permit protocols tolerating \(m<n/2\) faulty parties~\citep{MomoseRen2021}, and permissionless blockchain consensus, where the
security of Nakamoto's protocol relies on honest participants controlling a
majority of the computational power~\citep{Nakamoto2008}. These settings require
different assumptions about authentication, participation, and correctness, and
would therefore need their own game-theoretic analysis. Applying equilibrium
search to them could determine whether the framework recovers known protocols
and whether it finds more efficient alternatives.

Fundamentally, this work establishes a formal correspondence between
game-theoretic solution concepts and communication protocols, with the aim of
supporting systematic protocol discovery. For Byzantine agreement, we explicitly
construct this correspondence and prove, through the Nash--Pareto
characterization, that it captures the classical correctness requirements when the prior and the faulty strategies have full support. Our
worked examples then show how equilibrium search can recover a standard protocol
or identify a more communication-efficient alternative. We hope that analogous
correspondences can be developed for other communication problems and ultimately
implemented computationally to enable protocol discovery at larger scales.

\section*{Acknowledgments}
The authors thank Renato Renner for helpful discussions. S.D. acknowledges funding from the ETH Zurich Quantum Center.

\section*{Declaration of generative AI use}
During the preparation of this manuscript, S.D. used ChatGPT and Codex (OpenAI) to assist with editing, literature searches, code implementation, and the exposition of existing arguments. These tools did not originate any scientific ideas, results, or proofs.
The authors verified all AI-assisted material and take full responsibility for the manuscript.

\section*{Author contributions}
S.D. conceived and supervised the project, developed the final conceptual framework, revised the technical arguments, and led the writing of the manuscript. L.B. conceived and carried out the formal development and analysis of Sections \ref{sec:framework}--\ref{sec:sequential-equilibrium} and \ref{subsec:loyal-welfare}--\ref{subsec:main-theorem}. He authored the original project report~\citep{Biagi2026} on which the present paper is based. Both authors contributed to the final results and manuscript.

\section*{Competing interests}
The authors declare no conflict of interest.

\appendix
\renewcommand{\thetheorem} {\Alph{section}.\arabic{theorem}}
\section{Equivalence of the broadcast and consensus formulations}
\label{app:bgp-consensus-equivalence}

This appendix proves Theorem~\ref{thm:bgp-consensus-equivalence}, which allows the main text to use only the commander formulation of Def.~\ref{def:BGP}. We first define Byzantine consensus and then give the two standard reductions.

\begin{definition}[Byzantine consensus]
\label{def:byzantine-consensus}
A protocol solves \emph{Byzantine consensus} with $n$ generals and at most $m$ traitors if all loyal generals decide on the same output, and, whenever all loyal inputs equal $v$, their common output is $v$.
\end{definition}

\begin{theorem}[Equivalence of broadcast and consensus]
\label{thm:bgp-consensus-equivalence}
In the oral-message model with $n>3m$, a protocol solving Def.~\ref{def:BGP} can be transformed into one solving Def.~\ref{def:byzantine-consensus}, and conversely, under the same fault model.
\end{theorem}

\begin{proof}
Suppose first that protocol $\Pi_C$ solves the Byzantine consensus. In the commander formulation, suppose the commander sends its value $v$ to every lieutenant. To convert to the consensus formulation, we consider that each lieutenant uses the value received from the commander, or \retreat{} if none arrives, as its proposed value in $\Pi_C$. The commander uses $v$ as its own input. All generals then run $\Pi_C$, and each loyal lieutenant adopts its output as its final decision. Since $\Pi_C$ gives all loyal participants the same output, all loyal lieutenants agree, fulfilling condition \textbf{IC1} of the commander formulation. If the commander is loyal, condition \textbf{A1} gives every loyal lieutenant the same input $v$, so validity in $\Pi_C$ also fulfills \textbf{IC2} - which is only required if the commander is loyal. This direction does not use the threshold.

Conversely, suppose that $\Pi_B$ solves the commander formulation. Run $n$ instances of $\Pi_B$, one for each general $G_i$ acting as commander with its input $x_i$. After these instances terminate, every loyal general $G_\ell$ forms
\begin{equation}
    \mathbf{v}^{(\ell)}
    =\bigl(v^{(\ell)}_1,\dots,v^{(\ell)}_n\bigr),
\end{equation}
where $v^{(\ell)}_i$ is $G_\ell$'s decision in the instance commanded by $G_i$, and $v^{(i)}_i=x_i$. For every loyal commander $G_i$, \textbf{IC2} makes the $i$-th entry equal to $x_i$ for every loyal general. For every traitorous commander, \textbf{IC1} makes that entry the same for all loyal generals. Hence all loyal generals obtain the same vector $\mathbf{v}$.

Each loyal general outputs the majority value in $\mathbf{v}$, using a fixed tie-breaker. They agree because their vectors coincide. If all loyal inputs equal $x$, then at least $n-m>n/2$ entries come from loyal commanders and equal $x$, so the majority is $x$. Termination of $\Pi_C$ follows from the termination of each of the $n$ instances of $\Pi_B$. Thus the construction satisfies agreement, validity, and termination.
\end{proof}

Only the second reduction uses the numerical bound: it ensures that entries supplied by loyal commanders form a strict majority.

\section{The threshold \texorpdfstring{$n>3m$}{n > 3m}}
\label{app:threshold}

This appendix proves the two classical results stated in Section~\ref{sec:bgp-threshold}. Together, they establish the exact resilience threshold $n>3m$ used throughout the equilibrium analysis. The appendix is organized into two corresponding parts:

\begin{enumerate}
\item \textbf{Necessity.} No protocol solves the Byzantine Generals' Problem of Definition~\ref{def:BGP} when $n\leq 3m$ (Theorem~\ref{thm:impossibility}).
\item \textbf{Sufficiency.} The protocol $\mathrm{OM}(m)$ solves the problem when $n>3m$ (Theorem~\ref{thm:OM-correct}).
\end{enumerate}

\subsection{Necessity}
\label{app:impossibility}
For $n=2$ the claim is immediate.
Section~\ref{sec:bgp-threshold} sketches the impossibility argument for the base case $n=3$ and $m=1$; the rigorous proof for arbitrary protocols is given by \citet[Section~4]{PeaseShostakLamport1980}.

We now extend this base case to every $n\leq 3m$. Suppose, by contradiction, that a protocol $\Pi$ solves the problem for $n\leq 3m$ generals and at most $m$ traitors. We show that if $\Pi$ existed, it could be used to construct a protocol $\Pi'$ for three generals and one traitor. Since this is impossible, $\Pi$ cannot exist.

Call the generals in $\Pi$ Albanian and those in $\Pi'$ Byzantine. Partition the Albanian generals into three nonempty groups of size at most $m$, placing the Albanian commander in the group simulated by the Byzantine commander. Each Byzantine general simulates all Albanian generals in its group, while messages between groups are relayed by the corresponding Byzantine generals. Each Byzantine lieutenant adopts the output of a fixed Albanian lieutenant in its group. If the Byzantine lieutenant is loyal, all Albanian lieutenants it simulates are loyal and therefore have the same output by agreement in $\Pi$.

For the fixed partition above, a single faulty Byzantine general controls at most \(m\) simulated Albanian generals. Protocol $\Pi$ by assumption satisfies \textbf{IC1} and \textbf{IC2}. By \textbf{IC1} for $\Pi$, all loyal Albanian lieutenants have the same output. Hence the fixed Albanian representative chosen by each loyal Byzantine lieutenant has this same output, so all loyal Byzantine lieutenants agree. Thus, $\Pi'$ satisfies \textbf{IC1}.
If the Byzantine commander is loyal, it simulates the Albanian commander loyally. By \textbf{IC2} for $\Pi$, every loyal Albanian lieutenant follows the Albanian commander's order. The representative chosen by each loyal Byzantine lieutenant therefore has this output, so every loyal Byzantine lieutenant follows the Byzantine commander's order. Thus, $\Pi'$ also satisfies \textbf{IC2}.

Therefore, $\Pi'$ solves the problem for three generals and one traitor, contradicting the base case. Hence no such protocol $\Pi$ exists.

\subsection{Sufficiency}
\label{app:om-correctness}
\label{app:om-example}

The proof follows the two cases already visible for $n=4$ and $m=1$. If the commander is loyal and sends $v$, each loyal lieutenant receives two loyal copies of $v$ and at most one false value, so it outputs $v$. If the commander is a traitor and sends values $x,y,z$, all three loyal lieutenants exchange what they received and form the same vector $(x,y,z)$, so they agree on its majority. For larger $m$, the same two cases recur inside the calls to $\mathrm{OM}(m-1)$. We first formalize the loyal-commander case and then use it in the full induction.

\begin{lemma}
\label{lemma:IC2}
For all $m,k\geq 0$, Algorithm $\mathrm{OM}(m)$ satisfies \textbf{IC2} whenever $n>2k+m$ and at most $k$ generals are traitors.
\end{lemma}

\begin{proof}
We induct on $m$ and recall that \textbf{IC2} concerns only executions with a loyal commander.

\textit{Base case ($m=0$).} By \textbf{A1}, every loyal lieutenant receives the commander's value $v$, which $\mathrm{OM}(0)$ outputs.

\textit{Inductive step.} Assume the claim for $\mathrm{OM}(m-1)$ holds and let $m\geq 1$. The loyal commander first sends $v$ to every lieutenant. Each lieutenant then acts as commander in a run of $\mathrm{OM}(m-1)$ among $n-1$ generals. Since
\begin{equation}
    n-1>2k+(m-1),
\end{equation}
the induction hypothesis applies. In particular, whenever the sub-commander $G_j$ is loyal, every loyal recipient obtains $v_j=v$. Moreover, $n-1>2k$, so a strict majority of the lieutenants are loyal. Every loyal lieutenant therefore sees a majority of entries equal to $v$ and outputs $v$. This proves \textbf{IC2}.
\end{proof}

\begin{lemma}
\label{lemma:IC1}
For every $m\geq 0$, Algorithm $\mathrm{OM}(m)$ satisfies \textbf{IC1} whenever $n>3m$ and at most $m$ generals are traitors.
\end{lemma}
\begin{proof}
We induct on m and recall that \textbf{IC1} requires all loyal lieutenants to agree, regardless of whether the commander is loyal or a traitor.

\textit{Base case ($m=0$).} With no traitors, $\mathrm{OM}(0)$ satisfies both conditions by \textbf{A1}.

\textit{Inductive step.} Assume the result for $\mathrm{OM}(m-1)$ and let $n>3m$.

If the commander is loyal, Lemma~\ref{lemma:IC2} with $k=m$ gives \textbf{IC2}. Since every loyal lieutenant outputs the commander's value, \textbf{IC1} follows as well.

If the commander is a traitor, at most $m-1$ lieutenants are traitors, and
\begin{equation}
    n-1>3(m-1).
\end{equation}
The induction hypothesis therefore applies to every run of $\mathrm{OM}(m-1)$. Fix a lieutenant $G_j$. If $G_j$ is loyal, \textbf{IC2} makes every loyal recipient obtain the same value $v_j$ that $G_j$ received from the commander. If $G_j$ is a traitor, \textbf{IC1} still makes every loyal recipient obtain the same value $v_j$. Thus all loyal lieutenants form the same vector $(v_1,\dots,v_{n-1})$ and output the same majority, proving \textbf{IC1}. In this case \textbf{IC2} imposes no condition.

\begin{proof}[Proof of Theorem~\ref{thm:OM-correct}]
Lemma~\ref{lemma:IC1} shows that $\mathrm{OM}(m)$ satisfies \textbf{IC1}, while Lemma~\ref{lemma:IC2} with $k=m$ shows that it satisfies \textbf{IC2}. Therefore, $\mathrm{OM}(m)$ solves the Byzantine Generals' Problem whenever $n>3m$.
\end{proof}

\end{proof}

\section{Proofs for Section~\ref{sec:sequential-equilibrium}}
\label{app:recovery-proofs}

\label{app:nat-proof}
This appendix proves Theorem \ref{thm:nat-existence} by constructing a consistent natural recovery for $\OM$. To achieve this, we first introduce the fully-mixed assessments
$(\sigma^\varepsilon,\pi^\varepsilon)$ and  extract a convergent sequence whose limit satisfies Eqs.~\eqref{eq:nat-support}--\eqref{eq:nat-policy}. We then establish sequential rationality of this limit and show that it coincides on path with an $\OM$-induced assessment.
The proofs below use the notation of Section~\ref{sec:sequential-equilibrium}. Nature's prior $\rho$ remains fixed, and we work in the prior-supported restriction of $G^{(n,m)}$. Finally, $\ell_i(I)\in\{L,F\}$ represents the loyalty component of $G_i$'s type, which is known at information set $I$.

\subsection{Fully mixed perturbations}
\label{app:nat-perturbations}

To construct the fully-mixed assessments $(\sigma^\varepsilon,\pi^\varepsilon)$, we introduce small perturbations to the $\OM$ protocol, in order to give every feasible action positive probability and make Bayes' rule applicable at every information set.

\begin{definition}[Asymmetric perturbations]\label{def:asym-pert}
Fix $K>nR(m)$ and $0<\varepsilon<1$. At each non-terminal information set $I\in\mathcal I_i^{(r)}$, choose a distribution $q_i^\varepsilon(\cdot\mid I)$ on $A_i^{(r)}(I)$, subject only to
\begin{equation}
\label{eq:nat-fixed-q}
q_i^\varepsilon(\cdot\mid I)
=\delta_{\sigma_i^{\mathrm{OM}}(I)}
\qquad \text{if } \ell_i(I)=L \text{ and } \mathcal{G}(I)\neq\varnothing.
\end{equation}
Define the perturbed strategy $\sigma_i^\varepsilon$ of player $i$ by
\begin{equation}
\label{eq:nat-mixing}
\begin{aligned}
 \sigma_i^\varepsilon(\cdot\mid I)
 &=(1-\eta_i^\varepsilon(I))\cdot q_i^\varepsilon(\cdot\mid I)
   +\eta_i^\varepsilon(I)\cdot\operatorname{Unif}\bigl(A_i^{(r)}(I)\bigr),
 \\[1em]
 \eta_i^\varepsilon(I)
 &=
 \begin{cases}
  \varepsilon^K,&\ell_i(I)=L,\\
  \varepsilon,&\ell_i(I)=F.
 \end{cases}
\end{aligned}
\end{equation}
\end{definition}

The strategy mixes $q_i^\varepsilon$ with uniform errors, which are much rarer for loyal players than for faulty ones. The resulting profile $\sigma^\varepsilon$ is fully-mixed, and its Bayesian beliefs are
\begin{equation}
\pi_I^\varepsilon(x)
=\frac{\mathbb P_{\sigma^\varepsilon,\rho}(x)}
{\mathbb P_{\sigma^\varepsilon,\rho}(I)},
\qquad x\in I.
\end{equation}

Beliefs are extended by zero to nodes excluded by the prior. The remaining distributions $q_i^\varepsilon(\cdot\mid I)$ that are not fixed by Definition \ref{def:asym-pert} determine faulty behavior and loyal responses at bad information sets. To obtain sequential rationality in the  limit, we seek a joint selection of the unrestricted $\{q_{i}^{\varepsilon}\}_{i\in N}$ satisfying best-response conditions.

\begin{lemma}[Joint selection of perturbed strategies]
\label{lem:nat-selection}
\label{lem:recovery-completion}
For every $0<\varepsilon<1$, the distributions $q_i^\varepsilon(\cdot\mid I)$ left unrestricted by Definition \ref{def:asym-pert} can be selected jointly so that each is locally optimal within the perturbation class of Eq.~\eqref{eq:nat-mixing}.
\end{lemma}

\begin{proof}
We keep Eq.~\eqref{eq:nat-fixed-q} fixed and form a finite strategic game with one decision maker for each free distribution $q_i^\varepsilon(\cdot\mid I)$.
Its pure choices are the actions in $A_i^{(r)}(I)$, where choosing $a$ implements $(1 -\eta_i^\varepsilon(I))\delta_a+ \eta_i^\varepsilon(I)\operatorname{Unif}(A_i^{(r)}(I))$. Its payoff is the ex ante expected terminal utility of $G_i$.

No information set is visited twice along a play, so expected payoffs
are multilinear in these choices. A mixed choice
$q_i^\varepsilon(\cdot\mid I)$ therefore induces exactly the
distribution in Eq.~\eqref{eq:nat-mixing}. This is the agent
strategic-form construction of \citet[Section~12.5]{OsborneRubinstein1994}, which implies that the auxiliary game has a mixed Nash equilibrium \citep{Nash1950}.

At this equilibrium, every retained information set has positive reach
probability. Changing the distribution at $I$ will modify just the continuation, leaving the reach probability and the conditional belief at $I$ unchanged. Any conditional payoff improvement would therefore
increase the decision maker's ex ante payoff by the same amount
multiplied by $\mathbb P_{\sigma^\varepsilon,\rho}(I)>0$,
contradicting its Nash best-response condition.
\end{proof}

\subsection{Converging to the natural recovery}
\label{app:nat-support}

Since the game has finitely many information sets and actions, the perturbed assessments $(\sigma^{\varepsilon},\pi^{\varepsilon})$ belong to a finite product of compact probability simplices\footnote{The strategy profile and belief system are finite vectors of action and node probabilities, respectively. Each local distribution has nonnegative coordinates summing to one, hence lies in a probability simplex. Their finite product is closed and bounded in a finite-dimensional Euclidean space, hence compact.}. Hence, there exists a sequence $\varepsilon_p\downarrow0$ along which strategies and beliefs converge jointly:
\begin{equation}
\label{eq:nat-joint-limit}
(\sigma^{\varepsilon_p},\pi^{\varepsilon_p})
\longrightarrow
(\bar\sigma,\bar\pi)
\end{equation}
at every information set. The limiting assessment $(\bar\sigma,\bar\pi)$ is therefore consistent in the sense of Definition~\ref{def:seq-eq} and has Bayesian beliefs at every reached information set by continuity.

As the perturbation weights $\eta_i^{\varepsilon_p}(I)$ vanish, Eq.~\eqref{eq:nat-mixing} implies that $q_i^{\varepsilon_p}$ and $\sigma_i^{\varepsilon_p}$ have the same limit. Since $q_i^{\varepsilon_p}$ is fixed to the OM prescription at good loyal information sets, the limit satisfies
\begin{equation}
\label{eq:nat-limit-policy}
\bar\sigma_i(\cdot\mid I)=\delta_{\sigma_i^{\OM}(I)}.
\end{equation}
for every good loyal information set $I$.

We now establish that the belief system $\bar\pi$  satisfies the diagnosis support condition of Eq.~\eqref{eq:nat-support}. To achieve this, recall that a good information set admits at least one loyal-compliant history, and that every noncompliant history requires a loyal departure. The following lemma shows that the latter receive vanishing posterior probability along the selected sequence.
\begin{lemma}[Compliance dominates]
\label{lem:nat-dominance}
At every good information set $I$, uniformly over the unrestricted distributions in Definition~\ref{def:asym-pert},
\begin{equation}
\label{eq:nat-bound}
\pi_I^{\varepsilon_p}\bigl(I_+\setminus\mathcal G(I)\bigr)
=O\bigl(\varepsilon_p^{K-nR(m)}\bigr)
\longrightarrow0
\qquad (p\to\infty).
\end{equation}
\end{lemma}

\begin{proof}
Before the first loyal departure, the total history is compliant, so the acting loyal player's information set is good. Equations~\eqref{eq:nat-fixed-q}--\eqref{eq:nat-mixing} bound the conditional probability of this first departure by $\varepsilon_p^K$. Since there are at most $nR(m)$ individual action choices along a play, including the final decisions, we can write
\begin{equation}
\label{eq:nat-first-error}
\mathbb P_{\sigma^{\varepsilon_p},\rho}
(\text{at least one loyal departure})
\leq nR(m)\varepsilon_p^K
\end{equation}
and subsequent behavior does not affect this bound.

Fix now the node $x\in\mathcal G(I)$. Every loyal action on the tree path leading to it is prescribed by $\OM$ at a good information set and has probability at least $1-\varepsilon_p^K\geq1/2$ for sufficiently large $p$. By Eq.~\eqref{eq:nat-mixing} every faulty action has probability at least $\varepsilon_p/|A_j^{(s)}(J)|$ at the information set $J$ where it is chosen. Since $\rho(\mathbf t(x))>0$ and the path contains at most $nR(m)$ faulty choices, multiplying these bounds gives
\begin{equation}
\label{eq:nat-reach-lower}
\mathbb P_{\sigma^{\varepsilon_p},\rho}(I)
\geq\mathbb P_{\sigma^{\varepsilon_p},\rho}(x)
\geq c_I\cdot\varepsilon_p^{nR(m)}
\end{equation}
for all sufficiently large $p$, with $c_I>0$ independent of $p$ and of the unrestricted distributions.

Since every history in $I_+\setminus\mathcal G(I)$ contains a loyal departure, Bayes' rule and Eqs.~\eqref{eq:nat-first-error}--\eqref{eq:nat-reach-lower} give
\begin{equation}
    \pi_I^{\varepsilon_p}\bigl(I_+\setminus\mathcal G(I)\bigr)
    \leq\frac{nR(m)}{c_I}\cdot\varepsilon_p^{K-nR(m)}
    \longrightarrow0
    \qquad (p\to\infty),
\end{equation}
where $K>nR(m)$ by Definition~\ref{def:asym-pert}.
\end{proof}

Because nodes outside $I_+$ have zero probability throughout the sequence, Lemma~\ref{lem:nat-dominance} and the convergence in Eq.~\eqref{eq:nat-joint-limit} imply
\begin{equation}
\label{eq:nat-limit-support}
    \bar\pi_I\bigl(I\setminus\mathcal G(I)\bigr)=0.
\end{equation}
Thus, $\supp\bar\pi_I\subseteq\mathcal G(I)$ at every good information set, including terminal ones, establishing the diagnosis condition~\eqref{eq:nat-support}.

\subsection{Sequential rationality}
\label{app:nat-optimality}

To establish sequential rationality of $(\bar\sigma,\bar\pi)$, we start from a loyal player $G_i$ at a good non-terminal information set $I$. Although $I$ may contain noncompliant nodes, Eq.~\eqref{eq:nat-support} ensures that $\bar\pi_I$ is supported on loyal-compliant nodes. From every $x\in\supp\bar\pi_I$, Eq.~\eqref{eq:nat-policy} makes loyal players follow $\OM$, preserving compliance regardless of faulty behavior. Thus, their subsequent information sets are also good, and the same argument applies until the final decisions.
By Theorem~\ref{thm:OM-correct}, every terminal node reached from $x$ therefore satisfies $\mathbf{IC1}\wedge\mathbf{IC2}$, so Assumption~\ref{ass:payoff} gives
\begin{equation}
\label{eq:nat-ceiling}
U_i\bigl(x;\bar\sigma_i,\bar\sigma_{-i}\bigr)
=U_i^{\max}\bigl(\mathbf t(x)\bigr).
\end{equation}
No alternative continuation can exceed this ceiling at $x$. Averaging over $\bar\pi_I$ thus proves optimality of $\bar\sigma_i$ at any good information set $I$, given belief $\bar\pi_I$ and fixed strategies $\bar\sigma_{-i}$.

To prove sequential rationality at faulty and bad loyal information sets, we consider unilateral one-shot deviations from $\bar\sigma_i$.
Fix any such non-terminal information set $I\in\mathcal I_i^{(r)}$ and a feasible action $a\in A_i^{(r)}(I)$. For each $p$, we construct a strategy $\tau_i^{p,a}$ by replacing the distribution $q_i^{\varepsilon_p}(\cdot\mid I)$ with $\delta_a$, leaving all other prescriptions unchanged.
By Eq.~\eqref{eq:nat-mixing}, we obtain
\begin{equation}
\label{eq:nat-perturbed-deviation}
\tau_i^{p,a}(\cdot\mid I)
=(1-\eta_i^{\varepsilon_p}(I))\cdot\delta_a
+\eta_i^{\varepsilon_p}(I)\cdot\operatorname{Unif}\bigl(A_i^{(r)}(I)\bigr).
\end{equation}
As the perturbation vanishes, $\tau_i^{p,a}$ converges to the intended deviation from $\bar\sigma_i$. Moreover, $\tau_i^{p,a}$ retains a form compatible with Eq.~\eqref{eq:nat-mixing}, so Lemma~\ref{lem:nat-selection} ensures that it cannot improve the conditional expected payoff:
\begin{equation}
\label{eq:nat-local-inequality}
\sum_{x\in I}\pi_I^{\varepsilon_p}(x)\cdot
U_i\bigl(x;\sigma_i^{\varepsilon_p},\sigma_{-i}^{\varepsilon_p}\bigr)\geq
\sum_{x\in I}\pi_I^{\varepsilon_p}(x)\cdot
U_i\bigl(x;\tau_i^{p,a},\sigma_{-i}^{\varepsilon_p}\bigr).
\end{equation}
Since $U_i(x;\cdot,\cdot)$ is continuous in the strategy probabilities, taking the $p\to +\infty$ limit of Eq.~\eqref{eq:nat-local-inequality} rules out any profitable deviation $a$ under $(\bar\sigma,\bar\pi)$. Linearity of the conditional expected payoff in the action distribution at $I$ extends this result to every mixed one-shot deviation.

Together, Eq.~\eqref{eq:nat-ceiling} and the limit of Eq.~\eqref{eq:nat-local-inequality} rule out profitable one-shot deviations at every information set. By perfect recall (Lemma~\ref{lem:perfect-recall}) and the one-deviation principle~\citep[]{OsborneRubinstein1994}, we conclude that $(\bar\sigma,\bar\pi)$ is sequentially rational and, being consistent by Eq.~\eqref{eq:nat-joint-limit}, a sequential equilibrium.
\subsection{On-path coincidence with $\OM$}
\label{app:nat-encoding}

It remains to show that $(\bar\sigma,\bar\pi)$ coincides on path with an $\OM$-induced assessment. The loyal component $\bar\sigma_L$ follows $\OM$ at every on-path loyal information set by Eq.~\eqref{eq:nat-policy}, since these sets are good by Eqs.~\eqref{eq:nat-first-error} and~\eqref{eq:nat-joint-limit}. The sequential equilibrium established in ~\ref{app:nat-optimality} also makes $\bar\sigma_F$ a Nash equilibrium with $\bar\sigma_L$ fixed, hence a faulty-strategy completion in the sense of Lemma~\ref{lem:faulty-completion}.

Together with the on-path Bayesian beliefs $\bar\pi$ established in ~\ref{app:nat-support}, these properties show that $(\bar\sigma,\bar\pi)$ satisfies Definition~\ref{def:om-assessment} at every on path information set. Its sequential equilibrium property makes it a consistent protocol recovery, while Eqs.~\eqref{eq:nat-limit-policy} and \eqref{eq:nat-limit-support} make it natural. Setting $(\tilde\sigma^{\OM},\tilde\pi^{\OM}):=(\bar\sigma,\bar\pi)$ completes the proof of Theorem~\ref{thm:nat-existence}.

\subsection{Extension to other deterministic protocols}
\label{app:nat-general}
\label{app:general-recovery-extension}

Let $\mathcal P$ be a deterministic protocol implementable in $G^{(n,m)}$ that guarantees $\mathbf{IC1}\wedge\mathbf{IC2}$ for every prior-supported type profile and arbitrary faulty behavior. Replace $\OM$ by $\mathcal P$ in Definition~\ref{def:compliant-nodes} and Eq.~\eqref{eq:nat-fixed-q}, retaining the perturbations of Eq.~\eqref{eq:nat-mixing}.

Lemma~\ref{lem:nat-selection} selects locally optimal distributions $q_i^\varepsilon(\cdot\mid I)$ at faulty and bad loyal information sets. The proof of Lemma~\ref{lem:nat-dominance} also applies, since it uses only the prescribed loyal actions and the perturbation weights. Thus ~\ref{app:nat-support} yields a consistent limit that follows $\mathcal P$ at good loyal information sets and assigns belief only to $\mathcal P$-compliant nodes at every good information set.

At good loyal information sets, the assumed correctness of $\mathcal P$ and Assumption~\ref{ass:payoff} give the maximal payoff $U_i^{\max}(\mathbf t(x))$ at every node $x$ assigned positive belief. At faulty and bad loyal information sets, Eq.~\eqref{eq:nat-local-inequality} passes to the limit as in ~\ref{app:nat-optimality}, establishing sequential rationality. The identification in ~\ref{app:nat-encoding} then applies with $\mathcal P$ in place of $\OM$: the limit is a $\mathcal P$-encoded assessment and a consistent recovery that retains $\mathcal P$ at good loyal information sets.

\section{Proofs for Section~\ref{sec:agreement-encoding}}
\label{app:encoding-proofs}

This appendix proves the two results underlying the Nash--Pareto characterization. First, we show that the $\mathrm{OM}(m)$ assessment attains the largest possible loyal-conditioned welfare for every player. We then use it as a benchmark to prove both directions of Theorem~\ref{thm:main-equivalence}. Throughout, $\mathbb{P}_{\sigma}(z\mid\mathbf{t})$ denotes the probability of terminal node $z$ under strategy profile $\sigma$, conditional on the realized type profile $\mathbf{t}$.

\subsection{Welfare optimality of \texorpdfstring{$\mathrm{OM}(m)$}{OM(m)}}
\label{app:pareto-om-proof}

\begin{proof}[Proof of Lemma~\ref{lem:pareto-om}]
We must show that the $\mathrm{OM}(m)$ assessment maximizes every coordinate of the loyal-welfare vector. Fix a player $G_i$ and condition on $t_i=L$.

For every $\mathbf{t}\in\operatorname{supp}(\rho)$ with $t_i=L$, Theorem~\ref{thm:OM-correct} implies that every terminal node reached with positive probability under $\sigma^{\mathrm{OM}(m)}$ satisfies $\mathbf{IC1}\wedge\mathbf{IC2}$. Assumption~\ref{ass:payoff} therefore gives
\begin{equation}
    \sum_{z\in\mathcal{Z}}
    \mathbb{P}_{\sigma^{\mathrm{OM}(m)}}(z\mid\mathbf{t})u_i(z)
    =U_i^{\max}(\mathbf{t}).
\end{equation}
Averaging over $\rho(\mathbf{t}\mid t_i=L)$ yields
\begin{equation}
    \mathcal{W}_i
    \bigl(\sigma^{\mathrm{OM}(m)},\pi^{\mathrm{OM}(m)}\bigr)
    =
    \mathbb{E}_{\rho}
    \bigl[U_i^{\max}(\mathbf{t})\mid t_i=L\bigr].
\end{equation}

Now consider any assessment $(\sigma,\pi)$. For each type profile with $t_i=L$, the payoff ceiling in Eq.~\eqref{eq:Umax} gives
\begin{equation}
    \sum_{z\in\mathcal{Z}}
    \mathbb{P}_{\sigma}(z\mid\mathbf{t})u_i(z)
    \leq U_i^{\max}(\mathbf{t}).
\end{equation}
Taking the same conditional expectation shows that
\begin{equation}
    \mathcal{W}_i(\sigma,\pi)
    \leq
    \mathcal{W}_i
    \bigl(\sigma^{\mathrm{OM}(m)},\pi^{\mathrm{OM}(m)}\bigr).
\end{equation}
This holds for every player, so no assessment can Pareto-dominate the $\mathrm{OM}(m)$ assessment. It is therefore Pareto-efficient. Corollary~\ref{cor:om-onpath-pbne} also establishes that it is an on-path PBNE, and hence a Nash--Pareto equilibrium.
\end{proof}

\subsection{Characterization of agreement}
\label{app:main-equivalence-proof}

\begin{proof}[Proof of Theorem~\ref{thm:main-equivalence}]
We prove the two implications separately.

\emph{$(1)\Rightarrow(2)$.}
Suppose that $\mathcal{P}$ achieves agreement. Theorem~\ref{thm:agreement-onpath-pbne} shows that its protocol-encoding assessment $(\sigma^{\mathcal{P}},\pi^{\mathcal{P}})$ is an on-path PBNE. It remains to establish Pareto efficiency.

For every prior-supported type profile $\mathbf{t}$, agreement ensures that every terminal node reached with positive probability under $\sigma^{\mathcal{P}}$ satisfies $\mathbf{IC1}\wedge\mathbf{IC2}$. From assumption~\ref{ass:payoff},
\begin{equation}
    \sum_{z\in\mathcal{Z}}
    \mathbb{P}_{\sigma^{\mathcal{P}}}(z\mid\mathbf{t})u_i(z)
    =U_i^{\max}(\mathbf{t})
    \qquad\text{whenever }t_i=L,
\end{equation}
implying that each player attains the same coordinate-wise welfare bound established in the proof of Lemma~\ref{lem:pareto-om}. No assessment can Pareto-dominate $(\sigma^{\mathcal{P}},\pi^{\mathcal{P}})$, so it is Pareto-efficient and therefore a Nash--Pareto equilibrium.

\emph{$(2)\Rightarrow(1)$.}
We prove the contraposition. Suppose that $\mathcal{P}$ does not achieve agreement. By Definition~\ref{def:protocol-outcome}, there exist a type profile $\mathbf{t}^{\star}\in\operatorname{supp}(\rho)$ and a terminal node $z^{\star}$ such that
\begin{equation}
    \mathbb{P}_{\sigma^{\mathcal{P}}}
    (z^{\star}\mid\mathbf{t}^{\star})>0,
\end{equation}
and $z^{\star}$ violates $\mathbf{IC1}\wedge\mathbf{IC2}$. Choose any player $G_j$ that is loyal under $\mathbf{t}^{\star}$; such a player exists because $\mathbf{t}^{\star}\in\mathcal{T}_m$ and $n>m$. Assumption~\ref{ass:payoff} gives
\begin{equation}
    u_j(z^{\star})<U_j^{\max}(\mathbf{t}^{\star}),
\end{equation}
while every other terminal payoff under the same type profile is at most $U_j^{\max}(\mathbf{t}^{\star})$. Because $z^{\star}$ occurs with positive probability,
\begin{equation}
    \sum_{z\in\mathcal{Z}}
    \mathbb{P}_{\sigma^{\mathcal{P}}}(z\mid\mathbf{t}^{\star})u_j(z)
    <U_j^{\max}(\mathbf{t}^{\star}).
\end{equation}
Moreover, $\rho(\mathbf{t}^{\star}\mid t_j=L)>0$. Averaging over type profiles therefore yields the strict welfare inequality
\begin{equation}
    \mathcal{W}_j
    \bigl(\sigma^{\mathcal{P}},\pi^{\mathcal{P}}\bigr)
    <
    \mathcal{W}_j
    \bigl(\sigma^{\mathrm{OM}(m)},\pi^{\mathrm{OM}(m)}\bigr).
\end{equation}
For every other player $G_k$, Lemma~\ref{lem:pareto-om} gives the corresponding weak inequality. Hence the $\mathrm{OM}(m)$ assessment Pareto-dominates the encoding of $\mathcal{P}$. The latter is not Pareto-efficient and therefore cannot be a Nash--Pareto equilibrium. This proves the contrapositive and completes the equivalence.
\end{proof}

\section{Comparison with alternative equilibrium refinements}
\label{app:refinement-comparison}

This appendix explains why we define our Nash--Pareto criterion as a combination of on-path PBNE with loyal-conditioned Pareto efficiency. The latter condition is not the only possible refinement, but it performs the outcome comparison needed for our Theorem~\ref{thm:main-equivalence}; several standard alternatives address different questions.

\emph{Tremble-based refinements.}
Trembling-hand perfection \citep{Selten1975}, sequential equilibrium \citep{KrepsWilson1982}, and proper equilibrium \citep{Myerson1978} restrict behavior and beliefs following unlikely mistakes. They strengthen individual rationality and off-path consistency, but do not compare equilibrium outcomes according to the loyal players' shared agreement objective. In our framework, sequential equilibrium governs off-path behavior and beliefs, while Pareto efficiency selects among on-path equilibrium outcomes. Unlike the tremble-based refinement, it does so by comparing loyal players' equilibrium welfare directly, rather than by ranking deviations through their relative tremble probabilities.

\emph{Coalitional refinements.}
Strong equilibrium \citep{Aumann1959}, coalition-proof equilibrium \citep{BernheimPelegWhinston1989}, and $k$-resilient Nash equilibrium \citep{AbrahamDolevGonenHalpern2006} test stability against coordinated deviations. The required comparison here is different: Theorem~\ref{thm:main-equivalence} compares complete protocol encodings, and a welfare improvement need not correspond to a feasible deviation by a particular coalition at a particular information set. These refinements therefore do not directly characterize agreement-achieving encodings.

\emph{BAR Nash equilibrium.}
BAR models distinguish Byzantine, altruistic, and rational agents and study rational deviations in the presence of arbitrary Byzantine behavior. The BAR Nash refinements of \citet{GorelkinaLarakiReynouard2025} impose a fixed-point condition on rational strategies. Our two-type model instead asks whether the loyal prescription realizes a shared agreement objective, so loyal-welfare optimality is the relevant comparison.

Conditioning welfare on loyalty is essential. An unconditional expectation would also include branches on which $t_i=F$, although agreement imposes no objective on player $G_i$ there. A high faulty-type payoff could then offset a loss suffered when $G_i$ is loyal. The conditional welfare
\begin{equation}
    \mathcal{W}_i(\sigma,\pi)
    =
    \mathbb{E}_{\rho,\sigma}
    \bigl[u_i(Z)\mid t_i=L\bigr]
\end{equation}
prevents this compensation and aligns the Pareto comparison with Assumption~\ref{ass:payoff}. Thus, sequential equilibrium governs off-path beliefs and continuations, while loyal-conditioned Pareto efficiency supplies the on-path selection needed for the converse in Theorem~\ref{thm:main-equivalence}.

\newpage
\bibliographystyle{elsarticle-harv}
\bibliography{bibliography}

\end{document}